\documentclass[11pt,a4paper]{article}
\usepackage[margin=25mm]{geometry}
\usepackage{amsmath,amssymb,amsthm,booktabs,enumitem}
\usepackage{xcolor}
\definecolor{darkblue}{rgb}{0.25,0.25, 0.8}
\definecolor{winered}{rgb}{0.7,0.15,0.15}
\usepackage[hidelinks]{hyperref}
\usepackage[sort]{natbib}
\usepackage{graphicx}
\usepackage[font=small]{caption}
\usepackage{subcaption}
\hypersetup{colorlinks=true,linkcolor=darkblue,citecolor=darkblue,urlcolor=darkblue}
\usepackage{nicefrac}
\usepackage{algorithm}
\usepackage{algpseudocode}
\usepackage{tikz}
\usepackage{thmtools}
\usepackage{thm-restate}
\usepackage{etoolbox}
\newcommand{\appendixText}{}
\newcommand{\toappendix}[1]{\gappto{\appendixText}{{#1}}}
\newcommand{\lv}[1]{}
\newcommand{\sv}[1]{#1}

\usetikzlibrary{arrows.meta,positioning}
\usepackage{multirow}
\newcommand{\tablecheck}{\textcolor{green!50!black}{\ensuremath{\checkmark}}}

\usepackage{booktabs,tabularx,xcolor,colortbl}
\definecolor{rulewash}{HTML}{EFF5F9}
\usepackage{adjustbox,makecell}
\newcolumntype{Y}{>{\centering\arraybackslash}X}

\setlist[enumerate]{leftmargin=*,itemsep=3pt,topsep=4pt}
\newcommand{\myemph}[1]{\textcolor{winered}{\emph{#1}}}
\theoremstyle{definition}
\newtheorem{definition}{Definition}
\newtheorem{theorem}{Theorem}
\newtheorem{example}{Example}
\newtheorem{lemma}{Lemma}
\newtheorem{corollary}{Corollary}
\newtheorem{proposition}{Proposition}

\DeclareMathOperator{\periph}{periph}
\newcommand{\available}{\operatorname{Available}}

\newcommand{\eligible}{\operatorname{Eligible}}

\newcommand{\feasibles}{\mathcal F}

\newcommand{\therule}{PACT}
\newcommand{\therulelong}{Purchasing with Adaptive Contributions over Time}
\DeclareMathOperator{\cost}{cost}
\defcitealias{del-pet:stv-with-ties}{Delem.~et~al., 2025}
\newcommand{\partitionsize}[0]{K}

\usepackage{quoting}

\theoremstyle{definition}
\newtheorem{definitionvariant}{Definition}[definition]

\usepackage[dvipsnames]{xcolor}

\usepackage[sort&compress,nameinlink,capitalize]{cleveref}
\usepackage{comment}

\Crefname{claim}{Claim}{Claims}
\Crefname{proposition}{Proposition}{Propositions}
\crefname{definitionvariant}{definition}{definitions}
\Crefname{definitionvariant}{Definition}{Definitions}

\title{A Polynomial-Time Proportional and Committee-Monotone Rule for Ranked Ballots with Ties and General Constraints}

\author{%
\begin{tabular}{@{}c@{\hspace{2em}}c@{}}
Stanisław Kaźmierowski & Grzegorz Kwacz\\[-0.2em]
\small{University of Warsaw} & \small{University of Warsaw} \\[-0.2em]
\href{mailto:s.kazmierowski@uw.edu.pl}{\small{s.kazmierowski@uw.edu.pl}} &
\href{mailto:g.kwacz@mimuw.edu.pl}{\small{g.kwacz@mimuw.edu.pl}}
\\[0.5em]
Georgios Papasotiropoulos & Piotr Skowron \\[-0.2em]
\small{University of Warsaw} & \small{University of Warsaw} \\[-0.2em]
\href{mailto:gpapasotiropoulos@gmail.com}{\small{gpapasotiropoulos@gmail.com}}
& \href{mailto:p.skowron@mimuw.edu.pl}{\small{p.skowron@mimuw.edu.pl}}
\end{tabular}%
}

\date{}
\begin{document}
\maketitle
\vspace{-2em}

\begin{abstract}\noindent
We study proportionality in elections where voters submit rankings over candidates, possibly with ties, and the selected set of candidates must satisfy given feasibility constraints. These constraints specify which sets are valid outcomes. They can impose lower and upper bounds on the number of candidates selected from different categories, or prevent or require the joint selection of particular candidates. The framework also captures participatory budgeting with separate funding pools and many other collective decision problems. We introduce \therulelong{} (in short, \therule{}), the first rule satisfying Inclusion Proportionality for Solid Coalitions (IPSC) under arbitrary feasibility constraints using polynomially many arithmetic operations and calls to an oracle that tests extendability to a feasible outcome. For committee elections with weak rankings, \therule{} is also the first polynomial-time rule to jointly satisfy IPSC and committee monotonicity. For approval ballots, it coincides with Phragm\'en's sequential rule, making it the first rule for the setting considered to provide strong proportionality guarantees for approval ballots as well.\looseness-1
\end{abstract}

\section{Introduction}
Consider the setting of committee elections, where voters submit ranked ballots over the candidates they support, allowing for ties, and a committee of $k$ candidates has to be selected. A natural and established fairness requirement in this setting is Proportionality for Solid Coalitions (PSC)~\citep{dum:b:voting}: informally, each group of voters that agrees on a set of candidates ranked at least as high as all candidates outside the set should be guaranteed an amount of representation that is proportional to the size of the group. It is known that PSC can be combined with committee monotonicity---the requirement that increasing the committee size should not remove a previously selected candidate. Indeed, the recently proposed Solid Coalition Refinement (SCR) rule~\citep{azi-lea-pet-pet-rit:monotonic-proportionality-ranked} satisfies both properties and hence shows that proportionality and committee monotonicity are compatible. Nevertheless, an important computational question remained open: \emph{Can strong proportionality guarantees be achieved by a committee-monotone rule that runs in polynomial time, when voters report weak rankings over the candidates?}

Indeed, when ties are allowed, the refinement step of SCR requires solving a coNP-complete problem~\citep{azi-lea-pet-pet-rit:monotonic-proportionality-ranked,brill2023robust}. Polynomial-time algorithms are known only in special cases, such as strict rankings or approval ballots, or when certain parameters, such as the maximum number of candidates tied at any position in an individual ranking, are small~\citep{kwa-pap-sko:scr-and-general-constraints}.
On the other hand, efficiently computable proportional rules such as Single Transferable Vote (STV)~\citep{tideman:stv} together with its extension to weak orders~\citep{del-pet:stv-with-ties}, the Expanding Approvals Rule (EAR)~\citep{aziz2020expanding}, or ranked Method of Equal Shares~\citep{pet-pie-sko:c:participatory-budgeting-cardinal} all fail committee monotonicity. In this paper, we answer this question by introducing the \myemph{\therulelong{}} rule (in short \myemph{\emph{\therule{}}}).

\paragraph{General Constraints}
We define \therule{} in a substantially more general setting, where the allowed subsets of candidates in the solution, called \myemph{feasible outcomes}, may be subject to arbitrary constraints, instead of the standard cardinality constraint in committee elections.
We assume access to an oracle that determines whether a given set of candidates can be extended to a feasible outcome.
This allows us to
capture a variety of additional restrictions on the outcome. For example, candidates may be partitioned into categories, with lower and upper bounds on how many candidates can be selected from each category. Constraints may also prevent certain candidates from being selected together or require some candidates to be selected jointly. These restrictions can capture mutually exclusive alternatives and dependencies between candidates.
By appropriately choosing the feasibility constraints, this framework captures a variety of collective decision problems, including participatory budgeting with and without separate funding pools, committee elections with diversity constraints~\citep{conf/aaai/BredereckFILS18, conf/ijcai/CelisHV18}, and public decisions on multiple issues~\citep{conitzer2017fair, fre-kah-pen:variable_committee_elections, sko-gor:proportional_public_decisions}. Introducing auxiliary candidates and imposing constraints on their joint selection allows us to model further settings, including voting both for and against candidates~\citep{kra-pap-pie-sko:negative-votes} and collective scheduling, where voters' preferences over jobs are aggregated into a common schedule~\citep{sko-rza-pas:collective_scheduling, dur-pas:collective-scheduling}. For a more detailed discussion of how these settings can be represented through feasibility constraints, we refer to the discussion on feasibility constraints in \Cref{sec:model}, and to the recent articles by \citet{mas-pie-sko:group-fairness}, \citet{kwa-pap-sko:scr-and-general-constraints}, and \citet{sko:general-additive-proprank}.

\subsection*{Overview of the \therule{} Rule}

The idea is to give voters virtual money which they can jointly use to purchase candidates they find acceptable. We use a timeline on which, at each time $h$, every voter has an initial budget of $\nicefrac{h}{n}$ monetary units. These budgets decrease as candidates are purchased by the voters who support these candidates. Each candidate costs one monetary unit, unless the costs are stated explicitly, e.g., in participatory budgeting.

\therule{} constructs an outcome sequentially, purchasing one candidate in each round. A purchase is allowed only if the selected set is feasible or can be extended to a feasible outcome. To choose the next candidate, the rule simulates possible purchases over the timeline. For each candidate under consideration, it determines a starting time and decides how to divide the candidate's cost among voters at every time from that point onward. Each candidate is considered separately: at every relevant time, the payments towards this candidate must cover its full cost, and no voter is allowed to pay more than her remaining budget.

The distinctive feature of \therule{} is that these simulated payments may differ across the timeline. Where voters' budgets are smaller, the payment schedule may require a broad group of voters to pay for a given candidate. Where  budgets are larger, we limit the eligible payers for a candidate to a narrower group of supporters whose preferences more strongly favor that candidate. This leaves other voters' budgets available for alternatives they prefer. The candidate's cost remains fixed; only its division among voters varies over the timeline. Once the candidate is selected, the rule records its full payment schedule and updates the voters' balances along the timeline. It then proceeds to the next round, keeping all previous purchases and their payment schedules untouched.

The rule uses a technique called \myemph{refinement} to choose a candidate and determine its payment schedule. It starts with a large set of candidates and repeatedly makes this set smaller. When no further refinement is possible, the remaining set contains a unique available candidate, which the rule selects. These sets also determine who may pay. A voter may pay for a candidate in a given set only if she finds it acceptable and does not strictly prefer any candidate outside the set. Thus, shrinking the set restricts the eligible payers: a voter can no longer pay for a candidate if she prefers an excluded candidate to it. Each smaller set is assigned the earliest starting time from which every available candidate it contains can be paid for individually at that time and at all later times. Thus, the set determines who may pay between its starting time and the starting time of the next smaller set; the final set applies thereafter. Together, the sets and their starting times are used to construct the selected candidate's payment schedule. The rule is described in detail in \Cref{sec:the-rule}.

\begin{table}[t]
\centering
\definecolor{pactbest}{RGB}{237,245,249}
\definecolor{pactresult}{RGB}{24,88,62}
\definecolor{pactref}{RGB}{66,77,133}
\definecolor{pactred}{RGB}{180,46,46}
\newcommand{\pacthead}[3]{\shortstack{\textbf{\vphantom{Ag}#1}\\[1pt]
  \textcolor{pactref}{\footnotesize \vphantom{Ag}#2}\\[-1pt]
  \textcolor{pactref}{\footnotesize [#3]}}}
\newcommand{\pactentry}[1]{\textcolor{black}{#1}}
\newcommand{\pacttop}[1]{\cellcolor{pactbest}\pactentry{#1}}
\newcommand{\pactminus}{\textcolor{pactred}{$-$}}
\newcommand{\pactdegree}{\pacttop{prop.\ deg.\ $\geq(\ell-1)/2$}}
\newcommand{\pactone}{\pacttop{IPSC up to one}}
\newcommand{\pactyes}{\pacttop{Yes}}
\begingroup
\setlength{\tabcolsep}{6pt}
\renewcommand{\arraystretch}{1.38}
\resizebox{\linewidth}{!}{%
\begin{tabular}{l >{}c c c c c}
\noalign{\hrule height .9pt}
 & \textbf{PACT}
 & \raisebox{-1.95ex}{\pacthead{SCR}{Aziz et al.}{2025}}
 & \raisebox{-1.95ex}{\pacthead{EAR / PB-EAR}{Aziz and Lee}{2020, 2021}}
 & \raisebox{-1.95ex}{\pacthead{Approval-STV}{Delemazure and Peters}{2024}}
 & \raisebox{-1.95ex}{\pacthead{Ranked MES}{Brill and Peters}{2023}}
 \rule[-2.85ex]{0pt}{8.6ex}\\
\noalign{\hrule height .55pt}
\textbf{Proportionality guarantees} & & & & & \\
\quad Committee elections, weak rankings
 & \pactentry{IPSC} & \pactentry{IPSC} & \pacttop{rank-PJR+}
 & \pactentry{IPSC} & \pacttop{rank-PJR+} \\
\quad Committee elections, approvals
 & \pactdegree & \pactentry{prop.\ deg.\ $\leq 1$}
 & \pactminus & \pactminus & \pactdegree \\
\quad Arbitrary constraints, weak rankings
 & \pacttop{IPSC} & \pacttop{IPSC} & \pactminus & \pactminus & \pactminus \\
\quad Standard PB
 & \pactone & \pactminus & \pacttop{Budgeting IPSC} & \pactminus & \pactminus \\
\quad PB with arbitrary constraints
 & \pactone & \pactminus & \pactminus & \pactminus & \pactminus \\
\noalign{\hrule height .55pt}
\textbf{Other properties} & & & & & \\
\quad Polynomial time
 & \pactyes & \pactminus & \pactyes & \pactyes & \pactyes \\
\quad Committee monotonicity
 & \pactyes & \pactyes & \pactminus & \pactminus & \pactminus \\
\noalign{\hrule height .9pt}
\end{tabular}%
}
\endgroup

\caption{Comparison of PACT with other proportional rules for weak rankings.
We establish the guarantees for PACT in this paper. The remaining
results are known from the literature or are straightforward
strengthenings thereof. Shading indicates that no other entry in the same row provides a strictly stronger guarantee. 
Rank-PJR+ implies IPSC, but is incompatible with committee
monotonicity.
Budgeting IPSC and IPSC up to one project are incompatible.
For each axiom, we consider the rules under the same quota (Hare or
Droop), even when originally defined using a different one.}
\label{tab:contributions}
\end{table}

\subsection*{Our Contribution}

Our contribution is twofold:
\begin{enumerate}
\item We define the axiom of \myemph{Inclusion Proportionality for Solid Coalitions (IPSC)} for elections with general feasibility constraints. This is the first proportionality axiom for ranked ballots that is \myemph{always satisfiable under arbitrary feasibility constraints}. The previously studied Generalized Proportionality for Solid Coalitions (GPSC)~\citep{kwa-pap-sko:scr-and-general-constraints} is always satisfiable under matroid constraints; we show that this guarantee cannot be extended beyond matroids. Under matroid constraints, our axiom is strictly stronger than GPSC. It also implies several established proportionality axioms, including the original IPSC~\citep{aziz2021pb-ordinal} for committee elections. When voters' rankings reduce to approval ballots, our axiom implies Proportional Justified Representation Plus (PJR+)~\citep{brill2023robust} for committee elections and PJR for general matroid constraints~\citep{mas-pie-sko:group-fairness}.

\item Our main contribution is the \therule{} rule, which has four key properties:
\begin{enumerate}
\item It satisfies \myemph{IPSC under arbitrary feasibility constraints}. 
For participatory budgeting, where candidates have costs, it satisfies IPSC up to one project (\Cref{sec:pb}). To the best of our knowledge, it is the first rule with provable proportionality guarantees for participatory budgeting with additional constraints, such as minimum spending requirements for particular project categories or districts. Many cities divide the budget between districts, and some also ensure funding for particular project categories; see the \href{https://pabulib.org/}{Pabulib database}~\citep{fal-fli-pet-pie-sko-sto-szu-tal:pb-experiments}.

\item It is \myemph{polynomial-time computable}. This addresses a limitation of the SCR rule of~\citet{azi-lea-pet-pet-rit:monotonic-proportionality-ranked}, which, to the best of our knowledge, is the only previously
proposed rule for weak rankings that has been extended to
general feasibility constraints and shown to satisfy GPSC
under matroid constraints~\citep{kwa-pap-sko:scr-and-general-constraints}. Still, it is not known to be computable in polynomial time when voters express their preferences as weak orders. 

\item It is \myemph{committee-monotone} for the setting of committee elections. The rule orders the winning candidates so that every prefix, viewed as a committee of the corresponding size, satisfies IPSC. This resolves an open question posed by~\citet{azi-lea-pet-pet-rit:monotonic-proportionality-ranked}: whether, for weak rankings, a polynomial-time rule can jointly satisfy IPSC and committee monotonicity. Together with the two properties above, this also answers in the affirmative a question of~\citet{kwa-pap-sko:scr-and-general-constraints}: whether there is a polynomial-time rule for weak rankings that satisfies the proportionality and committee-monotonicity guarantees of SCR.\looseness-1

\item It provides \myemph{strong proportionality guarantees for approval ballots} under matroid constraints, as quantified by its \myemph{high proportionality degree}. This criterion measures how many approved winners members of sufficiently large, cohesive groups obtain on average. A high proportionality degree provides substantially stronger guarantees on this average than PJR+ alone~\citep{skowron:prop-degree}. The SCR rule offers only limited guarantees in this respect, as recently shown by~\citet{kwa-pap-sko:scr-and-general-constraints}, who explicitly asked whether a rule could preserve
the proportionality guarantees of SCR for ranked ballots
while performing better on approval ballots. We answer
this question affirmatively in terms of proportionality
degree.
For approval ballots, our rule coincides with Phragm\'en’s sequential rule (seq-Phragm\'en)~\citep{aaai/BrillFJL17-phragmen}, whose proportionality degree is at least $\nicefrac{(\ell-1)}{2}$~\citep{skowron:prop-degree}. To the best of our knowledge, this is the highest proportionality degree known for a committee-monotone rule that also satisfies PJR. It matches the proportionality degree guaranteed by the strong axiom of Extended Justified Representation Plus (EJR+)~\citep{brill2023robust}.
\end{enumerate}
\end{enumerate}

\noindent In \Cref{tab:contributions} we compare our rule with other established rules from the relevant literature.

\section{Model}\label{sec:model}

Let $C = \{c_1, c_2, \ldots, c_m\}$ be a set of $m$ \myemph{candidates}, $N = \{1, 2, \ldots, n\}$ a set of $n$ \myemph{voters}, and $\emptyset \neq \feasibles\subseteq2^C$ the family of \myemph{feasible outcomes}. By $\feasibles^*$ we denote the downward closure of $\feasibles$, i.e.,
\begin{align*}
\feasibles^* = \left\{W \subseteq C \colon  \text{there is $X \in \feasibles$ such that } W \subseteq X \right\} \text{.}
\end{align*}
In words, $\feasibles$ contains the valid final outcomes, while $\feasibles^*$ contains the partial outcomes that can be extended to some valid final outcome in $\feasibles$.
An election is a quadruple $E = (C, N, \feasibles, \mathcal{B})$, where $\mathcal{B}$ is the collection of ballots expressing voters' preferences over the candidates; we consider truncated ranked ballots, and discuss them in detail below. The goal of an election is to select a feasible set $W \in \feasibles$ that intuitively best represents voters' preferences.

\subsubsection*{Truncated Ranked Ballots}

Each voter $i \in N$ submits a ballot consisting of a set of approved candidates $A_i \subseteq C$, and a weak order $\succeq_i$ over this set. Candidates outside $A_i$ are assumed to be tied strictly below all candidates in $A_i$. For sets $P, Q \subseteq C$, we write $P \succeq_i Q$ if $p \succeq_i q$ for every $p \in P$ and $q \in Q$.

This model generalizes two classical preference models: approval preferences, where each voter $i$ is indifferent among all candidates in $A_i$, and ranked preferences, where $A_i = C$ for every voter $i$. We use this model for its generality and because it accommodates practical elections in which voters typically rank only some of the available candidates.\footnote{For example, truncated ballots occur in all 279 constituency elections for the New South Wales Legislative Assembly held in 2015, 2019, and 2023~\citep{green:nsw2015,green:nsw2019,green:nsw2023}. They also occur in all 12 American Psychological Association elections held between 1998 and 2009, all three Irish constituency elections recorded in PrefLib~\citep{mat-wal:c:preflib}, and all 1,079 Scottish local elections in the dataset studied by~\citet{mccune2024}.\looseness-1}

\subsubsection*{Feasibility Constraints}

We say that a family $\feasibles$ of feasible outcomes has a \myemph{matroid structure} if for all $W, W' \in \feasibles^*$ with $|W'| > |W|$ there exists $c \in W' \setminus W$ such that $W \cup \{c\} \in \feasibles^*$. Equivalently, $(C, \feasibles^*)$ is a matroid.

A number of elections can be represented in our framework using matroid constraints. Examples include elections with a fixed committee size, where $\feasibles = \{W \subseteq C \colon |W| = k\}$~\citep{FSST-trends, lac-sko:multiwinner-book}, and elections with category quotas~\citep{conf/aaai/BredereckFILS18, conf/ijcai/CelisHV18}. For the latter, suppose that $C$ is partitioned into categories $C_1,\ldots,C_q$, and feasible committees must contain exactly $k$ candidates, including at least $\ell_j$ and at most $u_j$ candidates from each category $C_j$. Thus,
\begin{align*}
\feasibles = \left\{W \subseteq C \colon |W| = k,\; \ell_j \leq |W \cap C_j| \leq u_j \text{ for all } j \in  \{1, \ldots, q\}\right\}.
\end{align*}
Another example is elections with a fixed committee size and a set of mandatory candidates, such as those selected in single-member constituencies via a majoritarian rule in mixed-member electoral systems; see~\citet{bay-bri-utk:mixed-prop-rules} for an analogous approach in participatory budgeting. The same model captures completing the outcome of a proportional but non-exhaustive rule: the candidates already selected must be retained while the remaining seats are filled~\citep{pet-pie-sko:c:participatory-budgeting-cardinal, fal-fli-pet-pie-sko-sto-szu-tal:pb-experiments}. In both cases, $\feasibles = \{W \subseteq C \colon |W| = k,\; C_0 \subseteq W\}$, where $C_0 \subseteq C$ is the fixed set of candidates that must be included.

There also exist other important types of constraints that need not have a matroid structure, most notably, the constraints encoding participatory budgeting~\citep{pet-pie-sko:c:participatory-budgeting-cardinal, sko:general-additive-proprank, rey-mal:survey-on-pb}. We will discuss participatory budgeting in more detail in \Cref{sec:pb}.

Our framework also accommodates elections with negative votes~\citep{bau-den:mav_trichotomous, zhou2019parameterized}; this can be done via the construction described by~\citet{kra-pap-pie-sko:negative-votes}. For each original candidate $c \in C$, we introduce a negative counterpart $\neg c$, forming the set $\overline{C} = \{\neg c \colon c \in C\}$. Voters may rank candidates together with their negative counterparts. For example, $a \succ_i \neg c \succ_i b$ indicates that voter $i$ cares most about selecting $a$, then about excluding $c$, and only then about selecting~$b$. If the goal is to select $k$ original candidates, we define
\begin{align*}
\feasibles = \{W \cup W' \colon W \subseteq C,\; W' \subseteq \overline{C},\; |W| = k,\; c \notin W \text{ for every } \neg c \in W'\}.
\end{align*}

For further examples of elections that fit our model and constraints arising in practice, we refer to the works of \citet{mas-pie-sko:group-fairness}, \citet{kwa-pap-sko:scr-and-general-constraints}, and \citet{sko:general-additive-proprank}.

\section{Proportionality Axioms}\label{sec:prop-axioms}

Let us now introduce our main proportionality axioms, which are based on the notion of a solid coalition. A \myemph{solid coalition} is a pair $(S,X)$ such that $\emptyset \neq S \subseteq N$, $\emptyset \neq X \subseteq \bigcap_{i \in S} A_i$, and every voter in $S$ weakly prefers every candidate in $X$ to every candidate outside $X$, that is $X \succeq_i C \setminus X$ for each $i \in S$.
This adapts the definition of solid coalitions by~\citet{aziz2020expanding} to truncated ballots.
The \myemph{periphery} of a solid coalition is
\begin{align*}
\periph_S(X) = \{c \in C : c \succeq_i x \text{ for some $i \in S$ and $x \in X$} \} \text{.}
\end{align*}
Informally, these are the candidates who are ranked at least as high as some candidate from $X$ by some voter from $S$.

The notion of proportionality that we build upon specifies when a coalition has the right to demand $\ell$ representatives~\citep{kwa-pap-sko:scr-and-general-constraints,mas-pie-sko:group-fairness}. Intuitively, given an outcome $W$, we compare the coalition's claim to $\ell$ representatives with each hypothetical counterclaim $T\subseteq W$ of the remaining voters. We say that the counterclaim $T$ is proportional to the coalition's claim $\ell$ if
\begin{align*}
\frac{|T|}{n - |S|} \leq \frac{\ell}{|S|}.
\end{align*}
We say that the coalition deserves $\ell$ representatives if its claim is compatible with every
hypothetical counterclaim $T\subseteq W$ that is proportional to $\ell$. GPSC requires every such claim to be met, counting elected candidates in the coalition's periphery as their representatives.

\refstepcounter{definition}
\begin{definitionvariant}[Generalized Proportionality for Solid Coalitions (GPSC)~\citep{kwa-pap-sko:scr-and-general-constraints}]\label{def:gpsc1}
Fix an outcome $W\in\feasibles$ and an integer $\ell\geq 1$. A solid coalition $(S,X)$ \myemph{deserves $\ell$ candidates in~$W$} if, for every $T\subseteq W$ with $|T|\leq\ell\cdot\nicefrac{n-|S|}{|S|}$, there is $Y\subseteq X$ with $|Y|\geq\ell$ such that $T\cup Y\in\feasibles^*$. The outcome $W$ satisfies \myemph{Generalized Proportionality for Solid Coalitions (GPSC)} if
\begin{align*}
|W\cap\periph_S(X)|\geq\ell
\end{align*}
for every integer $\ell\geq 1$ and every solid coalition $(S,X)$ that deserves $\ell$ candidates in $W$. \hfill $\lrcorner$
\end{definitionvariant}
\noindent \citet{kwa-pap-sko:scr-and-general-constraints} call this axiom \emph{Proportionality}; here, since we consider truncated ballots, solid coalitions are additionally required to approve all candidates in $X$.

Below we provide an alternative formulation of \Cref{def:gpsc1}, which will guide us towards an  extension of another proportionality axiom from the literature. Consider the following intuitive explanation. Fix an outcome $W$; we count representation as the number of elected candidates in the coalition periphery, that is, the coalition has $|W \cap \periph_S(X)|$ representatives. If the coalition were to receive an additional candidate, then a counterclaim $T$ of the other voters would be proportional if
\begin{align*}
\frac{|T|}{n - |S|} \leq \frac{(|W \cap \periph_S(X)| + 1)}{|S|}.
\end{align*}
Now, giving $S$ such an additional candidate should be guaranteed only if it does not invalidate any such hypothetical proportional counterclaim of the remaining voters.
Thus, $S$ can only demand additional representation if for each set of candidates $T \subseteq W$ that could be a potential claim of the other voters, we can find a set $Y$ that will increase the representation of $S$, and such that $T \cup Y \in \feasibles^*$. If, for some $T$, this is not possible, then the coalition $S$ is already proportionally represented. This leads to the following alternative formulation.

\addtocounter{definition}{-1}
\par
\refstepcounter{definition}
\phantomsection
\label{def:gpsc}
\refstepcounter{definitionvariant}

\begin{definitionvariant}[Generalized Proportionality for Solid Coalitions (GPSC)]\label{def:gpsc2}
An outcome $W \in \feasibles$ satisfies \myemph{Generalized Proportionality for Solid Coalitions (GPSC)} if for every solid coalition $(S,X)$, there exists $T \subseteq W$ with
$|T| \leq (|W \cap \periph_S(X)| + 1) \cdot \nicefrac{(n-|S|)}{|S|}$
such that for every
\begin{align*}
Y \subseteq X \ \text{ with }\  |Y| > |W \cap \periph_S(X)|, \ \text{ we have } \ T \cup Y \notin \feasibles^*. \tag*{\(\lrcorner\)}
\end{align*}
\end{definitionvariant}

While not apparent, the two formulations are indeed equivalent.\footnote{Proofs of results marked by $\scriptstyle \spadesuit$ are postponed to \Cref{app:proofs}.}

\begin{restatable}[$\scriptstyle \spadesuit$]{proposition}{propGpscTwoDefinitionsEquivalent}\label{prop:gpsc-two-definitions-equivalent}
\Cref{def:gpsc1} and \Cref{def:gpsc2} are equivalent.
\end{restatable}

\toappendix{
  \sv{\propGpscTwoDefinitionsEquivalent*}
\begin{proof}
Suppose first that $W$ satisfies \Cref{def:gpsc1}. Fix a solid coalition $(S,X)$ and write $p=|W\cap\periph_S(X)|$. Since the coalition has only $p$ representatives, it cannot deserve $p+1$ candidates in $W$. By negating the deservingness condition, there exists $T\subseteq W$ with
\begin{align*}
|T|\leq(p+1)\cdot\frac{n-|S|}{|S|}
\end{align*}
such that no set $Y\subseteq X$ with $|Y|\geq p+1$ satisfies $T\cup Y\in\feasibles^*$. Since $|Y|\geq p+1$ is equivalent to $|Y|>p$, this set $T$ witnesses \Cref{def:gpsc2}.

Conversely, suppose that $W$ satisfies \Cref{def:gpsc2}, but violates \Cref{def:gpsc1}. Then some solid coalition $(S,X)$ deserves $\ell$ candidates in $W$ while having only $p=|W\cap\periph_S(X)|<\ell$ representatives. Take the witness $T$ provided by \Cref{def:gpsc2}. Since $\ell\geq p+1$, we have
\[
|T|\leq(p+1)\cdot\frac{n-|S|}{|S|}
\leq\ell\cdot\frac{n-|S|}{|S|}.
\]
Deservingness therefore guarantees a set $Y\subseteq X$ with $|Y|\geq\ell>p$ and $T\cup Y\in\feasibles^*$. This contradicts the choice of $T$, completing the proof.
\end{proof}
}

\noindent
From now on we will focus on the second formulation, and refer to it as simply \Cref{def:gpsc}.

We would like to point out two appealing features of \Cref{def:gpsc}. First, it extends well-established proportionality notions to a richer preference model and to general feasibility constraints. Specifically, for committee elections with strict rankings, GPSC implies the Droop-quota version of Proportionality for Solid Coalitions (PSC)~\citep{aziz2020expanding}. For approval ballots, where each voter is indifferent between all approved candidates, GPSC is equivalent to Proportional Justified Representation (PJR) for elections under general feasibility constraints~\citep{mas-pie-sko:group-fairness}. This version of PJR further generalizes other established proportionality axioms for more specific election models, including PJR for committee elections~\citep{pjr26}.
Second, \Cref{def:gpsc} is always satisfiable for matroid constraints, as shown by~\citet{kwa-pap-sko:scr-and-general-constraints}.

However, there are also two drawbacks. First, the definition might not be satisfiable beyond matroid constraints, which we show below.

\begin{restatable}[$\scriptstyle \spadesuit$]{theorem}{thmGpscImpossibility}\label{thm:gpsc-impossibility}
For each family of feasible outcomes $\feasibles$ that does not have a matroid structure, there exists an election with $\feasibles$, where every outcome violates GPSC.
\end{restatable}

\toappendix{
  \sv{\thmGpscImpossibility*}
\begin{proof}
Since $\feasibles^*$ does not have a matroid structure, there exist $P,Q \in \feasibles^*$ such that $|P|<|Q|$ and $P\cup\{q\}\notin\feasibles^*$ for every $q\in Q\setminus P$. Consider an instance where every voter accepts all candidates and submits the same ballot:
\begin{align*}
P \succ Q\setminus P \succ C\setminus(P\cup Q).
\end{align*}
For any solid coalition containing all voters, the bound on $|T|$ in \Cref{def:gpsc} is zero. Thus, the only admissible set is $T=\emptyset$.

Fix an outcome $W\in\feasibles$. We consider two cases. If $P\not\subseteq W$, consider the solid coalition $(N,P)$. Its periphery is $P$, and the set $Y=P$ satisfies
$|Y|=|P|>|W\cap P|=|W\cap\periph_N(P)|.
$
However, $T\cup Y=P\in\feasibles^*$ for the only admissible set $T=\emptyset$. Hence, $W$ violates GPSC.

Now suppose that $P\subseteq W$. No candidate $q\in Q\setminus P$ can belong to $W$: otherwise, since $W\in\feasibles^*$ and $\feasibles^*$ is downward closed, we would have $P\cup\{q\}\in\feasibles^*$, contradicting the choice of $P$ and $Q$. Consequently,
$|W\cap(P\cup Q)|=|P|<|Q|.
$
Consider the solid coalition $(N,P\cup Q)$, whose periphery is $P\cup Q$. The set $Y=Q\subseteq P\cup Q$ therefore satisfies
$|Y|>|W\cap\periph_N(P\cup Q)|,$ while $T\cup Y=Q\in\feasibles^*$ for the only admissible set $T=\emptyset$. Thus, $W$ again violates GPSC. Since $W$ was arbitrary, no outcome satisfies GPSC.
\end{proof}
}

Second, even in committee elections, \Cref{def:gpsc} requires substantial agreement among voters before a coalition can claim additional representation. If a coalition currently has $p=|W\cap\periph_S(X)|$ representatives, its claim requires a set $Y\subseteq X$ with $|Y|\geq p+1$; all voters in the coalition must rank these candidates high. Inclusion PSC (IPSC), introduced for participatory budgeting by~\citet{aziz2021pb-ordinal}, strengthens GPSC by relaxing this cohesion requirement. Instead of limiting the coalition's claim to at most $|X|$ representatives, IPSC allows it to retain its current representation and claim one additional unelected candidate from $X$. The retained representatives need not belong to $X$: each may instead be ranked at least as high as some candidate in $X$ by only \emph{some} coalition members. Consequently, the coalition need only agree on a single additional candidate, rather than on a large set that would replace its current representation. This distinction matters particularly when voters tie many candidates near the top of their rankings, in particular for approval ballots. For committee elections, IPSC is equivalent to GPSC under strict rankings but strictly stronger when ties are allowed. Under approval ballots, IPSC corresponds to the Droop-quota version of Proportional Justified Representation Plus (PJR+)~\citep{brill2023robust} whereas GPSC extends only the much weaker PJR.

Below, we extend the definition of IPSC to general feasibility constraints. We first give the formal definition and then explain how it differs from the definition of GPSC.

\begin{definition}[Inclusion Proportionality for Solid Coalitions (IPSC)]\label{def:weak-ipsc}
An outcome $W \in \feasibles$ satisfies \myemph{Inclusion Proportionality for Solid Coalitions (IPSC)} if for every solid coalition $(S,X)$, there exists $T \subseteq W$ with $|T| \leq (|W \cap \periph_S(X)| + 1) \cdot \nicefrac{(n-|S|)}{|S|}$ such that for every
\begin{align*}
c \in X \setminus W, \ \text{~we have~} \ T \cup (W \cap \periph_S(X)) \cup \{c\} \notin \feasibles^*. \tag*{\(\lrcorner\)}
\end{align*}
\end{definition}

Both definitions ask whether a coalition could obtain more representation alongside every set $T\subseteq W$ within the stated size bound. If some such $T$ rules this out, the coalition has no justified claim; the axiom requires such a $T$ for every solid coalition. The two definitions differ in how the increased representation is obtained. In \Cref{def:gpsc}, it must be provided by a set $Y\subseteq X$ with $|Y|>|W\cap\periph_S(X)|$. Thus, every candidate used to justify the claim must belong to $X$. In \Cref{def:weak-ipsc}, the corresponding set is $(W\cap\periph_S(X))\cup\{c\}$, where $c\in X\setminus W$. Here, the coalition keeps its current representatives and adds one candidate from $X$. Its existing representatives need not belong to $X$. The coalition needs to present only one unselected candidate in order to justify its claim.

The strength of IPSC is that it addresses both of the aforementioned drawbacks of GPSC. First, under matroid constraints, where GPSC is always satisfiable, IPSC is strictly stronger than GPSC.

\begin{restatable}[$\scriptstyle \spadesuit$]{proposition}{propIpscIsStrongerThanGpscOnMatroids}\label{prop:ipsc-is-stronger-than-gpsc-on-matroids}
If $\feasibles$ has a matroid structure, then IPSC implies GPSC. The reverse implication does not hold.
\end{restatable}

\toappendix{
  \sv{\propIpscIsStrongerThanGpscOnMatroids*}
\begin{proof}
Let $W\in\feasibles$ satisfy IPSC, and fix a solid coalition $(S,X)$. Write $R=W\cap\periph_S(X)$ to denote the set of representatives of $S$. By IPSC, there exists $T\subseteq W$ with $|T|\leq (|R|+1)\cdot\nicefrac{n-|S|}{|S|}$ such that $T\cup R\cup\{c\}\notin\feasibles^*$ for every $c\in X\setminus W$.

Set $T'=T\setminus\periph_S(X)$. Clearly, $T'\subseteq W$, and $T'$ satisfies the same size bound. Moreover, since $T\subseteq W$, we have $T'\cup R=T\cup R$. Consequently,
\begin{align}\label{eq:ipsc-gpsc-proof-eq}
T'\cup R\cup\{c\}\notin\feasibles^* \qquad \text{for every } c\in X\setminus W.
\end{align}

We show that $T'$ witnesses GPSC for $(S,X)$. Suppose, towards a contradiction, that there exists $Y\subseteq X$ with $|Y|>|R|$ and $T'\cup Y\in\feasibles^*$. From the definition of $T'$ we get that it is disjoint from both $Y$ and $R$. Hence,
$|T'\cup Y|=|T'|+|Y|>|T'|+|R|=|T'\cup R|.$ Both $T'\cup Y$ and $T'\cup R$ belong to $\feasibles^*$, the latter because it is a subset of $W$. By matroid augmentation, there exists $c\in (T'\cup Y)\setminus(T'\cup R)=Y\setminus R$
such that $T'\cup R\cup\{c\}\in\feasibles^*$. However, $Y\subseteq X \subseteq\periph_S(X)$ implies $Y\setminus R = Y\setminus W \subseteq X\setminus W$. Thus, $c\in X\setminus W$, contradicting \eqref{eq:ipsc-gpsc-proof-eq}.
Hence, $T'$ witnesses GPSC for $(S,X)$. Since the coalition was arbitrary, $W$ satisfies GPSC.

To see that the reverse implication fails, consider an election with five voters, four candidates $C = \{a, b, c, d\}$, and a committee size of three. Thus, $\feasibles^* = \{W\subseteq C: |W| \leq 3\}$ is a uniform matroid. The voters submit approval ballots:
\begin{align*}
A_1=A_2=\{a,c\}, \qquad A_3=A_4=\{b,c\}, \qquad A_5=\{d\},
\end{align*}
viewed as weak rankings in which all approved candidates are tied above all unapproved candidates. Consider the outcome $W=\{a,b,d\}$.

We first verify that $W$ satisfies GPSC. For any nonempty coalition $S\subseteq\{1,2\}$, its solid set $X$ is contained in $\{a,c\}$, and its periphery contains exactly one elected candidate, namely $a$. Choose $T=\{b,d\}$. Since $|S|\leq 2$, we have
\begin{align*}
|T|=2\leq 2\cdot\frac{5-|S|}{|S|}.
\end{align*}
If there exists a set $Y\subseteq X$ with $|Y|>1$,
then necessarily $Y=X=\{a,c\}$, and
$T\cup Y=C\notin\feasibles^*$. Hence, $T$ witnesses GPSC. The case of a nonempty coalition $S\subseteq\{3,4\}$ is symmetric, using $T=\{a,d\}$. If $S$ contains voters from both these groups, then $X=\{c\}$, while its periphery contains both $a$ and $b$, so GPSC holds with $T=\emptyset$. Finally, the only solid coalition containing voter~5 is $(\{5\},\{d\})$, which is already represented by $d$. This covers all solid coalitions.

However, $W$ violates IPSC. Consider $S=\{1,2,3,4\}$ and $X=\{c\}$. Its periphery is $\{a,b,c\}$, and thus $R=W\cap\periph_S(X)=\{a,b\}$. Any IPSC witness would have to satisfy
\begin{align*}
|T|\leq (|R|+1)\cdot\frac{n-|S|}{|S|}
=3\cdot\frac{1}{4}<1.
\end{align*}
Consequently, $T=\emptyset$. Yet
$T\cup R\cup\{c\}=\{a,b,c\}\in\feasibles^*.$ Thus, no IPSC witness exists for this coalition, proving that GPSC does not imply IPSC even for committee elections.
\end{proof}
}

Second, IPSC remains satisfiable under arbitrary feasibility constraints, including non-matroids, where outcomes satisfying GPSC may not exist.

\begin{proposition}
For each election there exists an outcome satisfying IPSC.
\end{proposition}
\noindent The proof is constructive and is given in \Cref{sec:prop}, where we show that the outcome of \therule{} satisfies IPSC for every family of feasible outcomes.

Since GPSC generalizes established proportionality axioms for election models with matroid constraints (cf.\ the discussion below \Cref{prop:gpsc-two-definitions-equivalent}), \Cref{prop:ipsc-is-stronger-than-gpsc-on-matroids} implies that IPSC does so as well. This makes IPSC a natural extension of established proportionality notions to the most general class of feasibility constraints.

\section{The \therule{} Rule}\label{sec:the-rule}

In this section, we introduce \therulelong{} (\therule{}), a sequential rule based on a purchasing mechanism similar to seq-Phragm\'en~\citep{lac-sko:multiwinner-book}, in which voters can be thought of as earning virtual money over time. The design is guided by two principles:
\begin{itemize}
    \item \myemph{Early representation:} We aim to initiate purchases as early as possible, even if this requires contributions from voters who do not rank the purchased candidate particularly highly.
    \item \myemph{Support refinement:} As more money becomes available, we aim to finance the same purchase through increasingly restrictive sets of eligible supporters, more aligned with the selection.
\end{itemize}
The distinctive feature of our rule is that it considers all budget levels $h\in[0,+\infty)$ simultaneously. At each budget level, every voter is initially endowed with $h/n$ monetary units. During a purchase, \therule{} can choose different voter contributions on each of these levels. This allows us to initiate a purchase early while adopting more restrictive financing arrangements at higher budget levels. The following example illustrates how the two principles are combined.

\begin{figure}[tbp]
    \centering
    \begin{subfigure}[t]{0.48\linewidth}
        \centering
        \includegraphics[width=\linewidth]{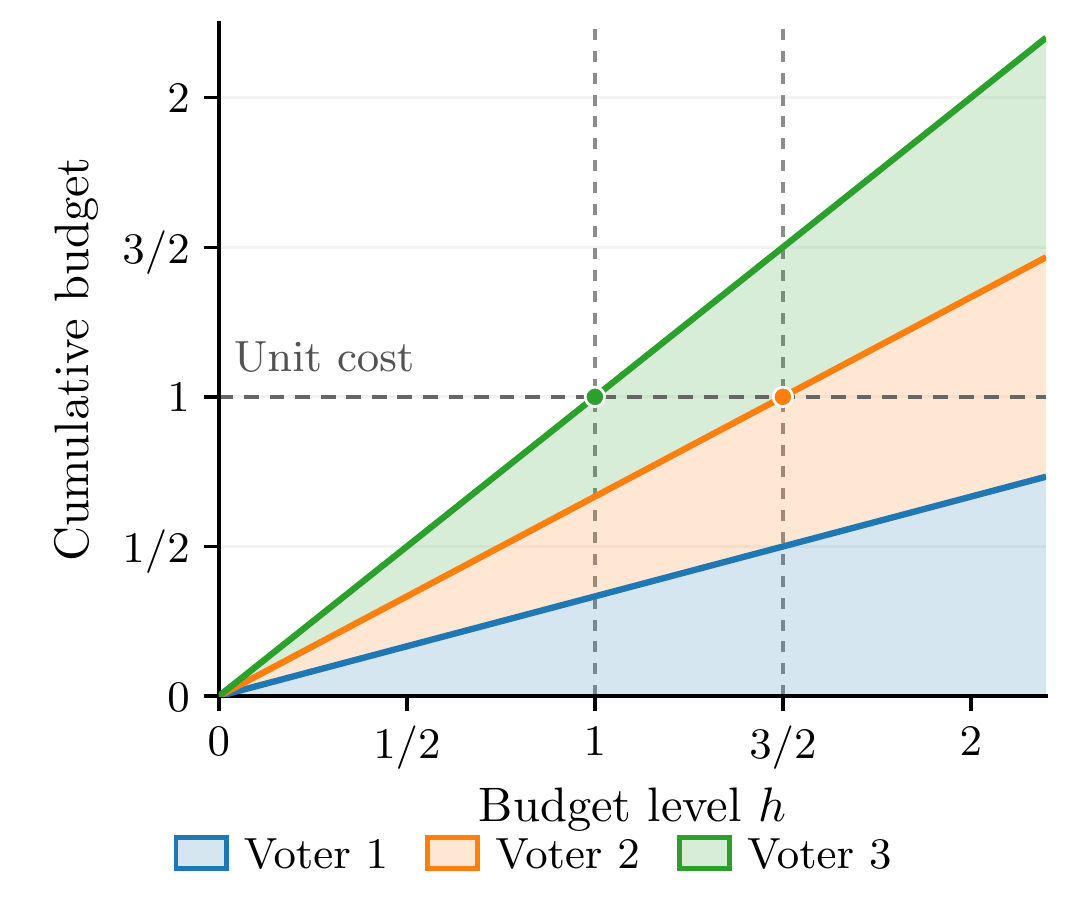}
        \caption{Budgets before the purchase.}
        \label{fig:three-voters-before}
    \end{subfigure}
    \hfill
    \begin{subfigure}[t]{0.48\linewidth}
        \centering
        \includegraphics[width=\linewidth]{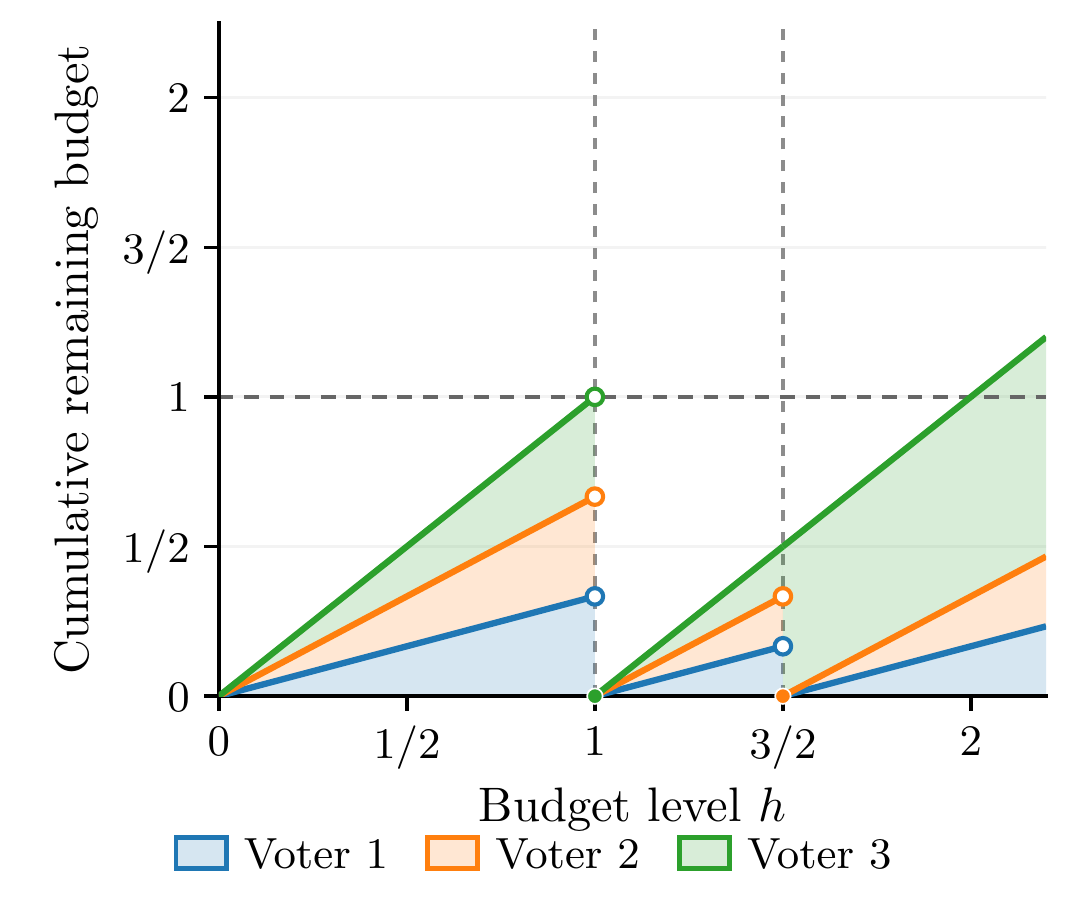}
        \caption{Budgets after purchasing candidate $a$.}
        \label{fig:three-voters-after}
    \end{subfigure}
    \caption{Budgets in \Cref{ex:multiwallet-intuition}. The height of each shaded area represents the budget of the corresponding voter. The vertical dashed lines indicate the budget levels $h=1$ and $h=3/2$.}
    \label{fig:multiwallet-intuition}
\end{figure}

\begin{example}\label{ex:multiwallet-intuition}
Consider an election with two candidates, $a$ and $b$, and three voters with the following preferences:
\begin{center}
    \begin{tabular}{ccl}
        \toprule
        Voters & Number & Acceptable preferences\\
        \midrule
        $1,2$ & 2 & $a\succ b$\\
        $3$ & 1 & $b\succ a$\\
        \bottomrule
    \end{tabular}
\end{center}
At budget level $h=1$, all three voters can jointly finance the purchase of either candidate from $\{a,b\}$. To narrow the sets of eligible payers, we seek to refine the set $\{a,b\}$ of candidates under consideration: once a candidate is excluded from the set, voters who strictly prefer her to the candidate being considered for purchase are no longer eligible to finance the purchase.

Refining $\{a,b\}$ to $\{a\}$ thus excludes voter $3$ from financing $a$, whereas refining it to $\{b\}$ excludes voters $1$ and $2$ from financing $b$. The former refinement becomes affordable at level $h=3/2$, while the latter becomes affordable only at level $h=3$. Since our rule seeks to refine the support at the earliest possible budget level, it selects $a$.

Rather than postponing the purchase until level $h=3/2$, the rule combines both financing arrangements: it purchases $a$ using the resources of all three voters at levels $1\leq h<3/2$, and only those of voters $1$ and $2$ at levels $h\geq 3/2$. The budgets before and after the purchase are illustrated in \Cref{fig:multiwallet-intuition}.
\hfill $\lrcorner$
\end{example}

In the remainder of this section, we formalize the rule. We first specify which voters are eligible to finance a purchase and when their resources are sufficient to initiate it. We then introduce the selection procedure, which determines the candidate to be purchased and the corresponding sets of eligible payers at different budget levels. Next, we specify how the cost of a purchase is distributed among these voters. Finally, we combine these ingredients into a complete description of the rule.

\subsection{Eligibility, Affordability, and Qualification}

Throughout the selection process, we denote by $W\in\feasibles^*$ the set of candidates purchased so far and by $b_{i,h}$ the remaining budget of voter $i$ at budget level $h$. Initially, $W=\emptyset$ and $b_{i,h}=\nicefrac{h}{n}$ for every $i\in N$ and $h\geq 0$. We assume that each candidate costs one unit of money.

We say that a candidate $c\in C\setminus W$ is \myemph{available} if $W\cup\{c\}\in\feasibles^*$. We denote the set of available candidates by
\begin{align*}
    \available(W)=\{c\in C\setminus W\colon W\cup\{c\}\in\feasibles^*\}\text{.}
\end{align*}

To formalize the idea of support refinement, we first specify which voters are eligible to finance the purchase of a candidate with respect to a given set of candidates.

\begin{definition}[Eligible payers]
For a set of candidates $P\subseteq C$ and a candidate $c\in P$, the set of voters eligible to pay for $c$ with respect to $P$ is defined as
\begin{align*}
    \eligible_c(P)=\{i\in N\colon c\in A_i \text{ and } \{c\}\succeq_i C\setminus P\}\text{.} \tag*{\(\lrcorner\)}
\end{align*}
\end{definition}

In other words, a voter is eligible to finance a candidate if she approves the candidate and does not strictly prefer any candidate outside the set under consideration. Consequently, narrowing the set of candidates $P$ imposes increasingly restrictive conditions on the voters eligible to finance a purchase. This is formalized through the following lemma.

\begin{lemma}[Eligibility monotonicity]\label{thm:elig-monotone}
For every $c\in P\subseteq Q\subseteq C$, we have $\eligible_c(P)\subseteq\eligible_c(Q)$.
\end{lemma}

\begin{proof}
Since $P\subseteq Q$, we have $C\setminus Q\subseteq C\setminus P$. Thus, every voter who approves $c$ and ranks her at least as high as every candidate outside $P$ also ranks her at least as high as every candidate outside $Q$.
\end{proof}

We next specify when the eligible voters have sufficient resources to finance a purchase.

\begin{definition}[Affordability]\label{def:affordability}
A candidate $c\in P\subseteq C$ is \myemph{$(P,h)$-affordable} if
\begin{align*}
    \sum_{i\in\eligible_c(P)}b_{i,h}\geq 1\text{.}
\end{align*}
Given a partial outcome $W$, a set of candidates $P\subseteq C$ is \myemph{affordable at level $h$} if every candidate $c\in P\cap\available(W)$ is $(P,h)$-affordable.  \hfill $\lrcorner$
\end{definition}

Note that, for a set to be affordable, only the candidates that are considered for election need to be affordable, and the affordability is checked independently for each of them with respect to the current voters' budgets.

Since voter contributions towards candidates can vary between budget levels, a set of candidates that is affordable at a given budget level may not be affordable at a higher level. 
As we will require that each purchase is financed at all budget levels above the level at which it is initiated, we introduce the following stronger requirement.

\begin{definition}[Qualification]\label{def:qualification}
A set of candidates $P\subseteq C$ \myemph{qualifies at level $h$} if $P \cap \available(W) \neq \emptyset$ and $P$ is affordable at every level $g \geq h$. \hfill $\lrcorner$
\end{definition}

Note that we additionally require the set $P$ to contain at least one available candidate, as the qualifying sets will guide a procedure that selects candidates to elect.

\subsection{The Selection Procedure}
\label{subsec:selection}

The selection of a candidate proceeds by constructing a sequence of increasingly narrow qualifying sets. In accordance with the principle of early representation, we start with a set that qualifies earliest, that is, at the lowest possible budget level~$h$. We then implement the principle of support refinement by seeking progressively smaller qualifying subsets, each at the lowest budget level at which such a refinement is possible.

Given the current partial outcome $W$ and the remaining budgets $b_{i,h}$, the rule selects and purchases the next candidate as follows:
\begin{enumerate}
    \item \myemph{Initialization:} We find the earliest time, that is, the smallest budget level $h_1\geq 0$, at which some set $P_1\subseteq C$ qualifies.

    \item \myemph{Refinement:} Given a qualifying set $P_j$ and its corresponding budget level $h_j$, we find the smallest budget level $h_{j+1}\geq h_j$ at which some proper subset $P_{j+1}\subsetneq P_j$ qualifies. We repeat this step until no proper subset of the current set qualifies at any budget level.

    \item \myemph{Purchase:} Let $P_u$ be the final set in the sequence and let $c$ be its unique available candidate. For every budget level $h\geq h_1$, let $P[h]$ denote the last set $P_j$ in the sequence of refined subsets such that $h_j\leq h$. We charge a total of one monetary unit to voters from $\eligible_c(P[h])$, without exceeding their remaining budgets at level $h$. No payments are collected at budget levels $h<h_1$. The distribution of payments among eligible voters is discussed in \Cref{sec:payment-methods}. Finally, we update $W$ by adding $c$.
\end{enumerate}
Whenever several sets qualify at the same minimum budget level in the initialization or refinement step, we choose one of them arbitrarily.

We refer to the resulting sequence of sets and their corresponding budget levels
\begin{align}\label{eq:refinement_chain}
    P_1\supsetneq P_2\supsetneq\cdots\supsetneq P_u\text{,} \qquad h_1\leq h_2\leq\cdots\leq h_u\text{,}
\end{align}
as a \myemph{refinement chain}.

By \Cref{thm:elig-monotone}, the refinement chain induces a nested sequence of eligible payer sets:
\begin{align*}
    \eligible_c(P_1)\supseteq\eligible_c(P_2)\supseteq\cdots\supseteq\eligible_c(P_u)\text{.}
\end{align*}
Thus, as the budget level increases, the set of voters eligible to finance the purchase can only shrink.
The following proposition establishes that a refinement chain can be initiated whenever there exists an available candidate approved by at least one voter, and that the refinement process cannot terminate with more than one available candidate.

\begin{proposition}\label{thm:refinement-possible}
The following statements hold:
\begin{enumerate}
    \item If there exists an available candidate approved by at least one voter, then some set containing this candidate qualifies at level $n(|W|+1)$.
    \item If a set $P$ qualifies at some budget level and $|P\cap\available(W)|>1$, then some proper subset $R\subsetneq P$ qualifies at level $n(|W|+1)$.
\end{enumerate}
\end{proposition}

\begin{proof}
\myemph{Statement 1.} Let $c$ be an available candidate approved by some voter $i$. Consider the set
\begin{align*}
    P=\{x\in C\colon x\succ_i c\}\cup\{c\}\text{.}
\end{align*}
By construction, voter $i$ approves every candidate in $P$ and weakly prefers every candidate in $P$ to every candidate outside $P$. Hence, $i\in\eligible_x(P)$ for every $x\in P$.

At each budget level, voter $i$ could have spent at most one monetary unit on each previously purchased candidate. Consequently, for every $h\geq n(|W|+1)$, we have
\begin{align*}
    b_{i,h}\geq\nicefrac{h}{n}-|W|\geq 1\text{.}
\end{align*}
Thus, every candidate in $P\setminus W$ is $(P,h)$-affordable at every such budget level. Since $P$ contains an available candidate, namely $c$, it qualifies at level $n(|W|+1)$.

\myemph{Statement 2.} Let $P$ be a qualifying set containing more than one available candidate. Take any candidate $c\in P\cap\available(W)$ and any voter $i\in\eligible_c(P)$, whose existence follows from qualification. Let $a$ be one of the most preferred candidates of voter $i$ in $P\cap\available(W)$ and consider the set
\begin{align*}
    R=\{x\in C\colon x\succ_i a\}\cup\{a\}\text{.}
\end{align*}
Since $a\succeq_i c$ and $i\in\eligible_c(P)$, no candidate outside $P$ is strictly preferred to $a$ by voter $i$. Hence, $R\subseteq P$. Furthermore, by the choice of $a$, we have $R\cap\available(W)=\{a\}$. Since $P$ contains more than one available candidate, it follows that $R\subsetneq P$.

As voter $i$ approves $c$ and $a\succeq_i c$, she also approves $a$. Applying the same argument as in the proof of Statement~1, we conclude that $R$ qualifies at level $n(|W|+1)$.
\end{proof}

Since each refinement strictly reduces the size of the considered set, a refinement chain consists of at most $|C|$ sets. By \Cref{thm:refinement-possible}, its final set contains exactly one available candidate.

To ensure that the minimum budget levels sought during the initialization and refinement steps are attained, it suffices to require that the remaining budgets are right-continuous functions of $h$. Indeed, if a set qualifies at every budget level strictly above $h$, then, by right-continuity, it is also affordable at level $h$ and hence qualifies at this level. Since there are finitely many candidate sets, the required minima are attained. Minimax payments, introduced in \Cref{sec:payment-methods}, preserve right-continuity by \Cref{clm:balance-representation}.

\subsection{Payments}\label{sec:payment-methods}

We now specify how the cost of each purchase is distributed among the eligible payers. While the proportionality guarantees established in \Cref{sec:prop} do not depend on the particular choice of a payment mechanism satisfying the requirements of \Cref{subsec:selection}, we adopt minimax payments for two reasons:
\begin{itemize}
    \item \myemph{Computational efficiency:} They allow us to represent the remaining budgets compactly and compute our rule in polynomial time (\Cref{sec:polynomial}).

    \item \myemph{Consistency with seq-Phragm\'en:} Under approval preferences, our rule with minimax payments coincides with Phragm\'en's sequential rule (\Cref{sec:phragmen-reconstruction}).
\end{itemize}

The idea behind minimax payments is to minimize the largest remaining budget among the eligible payers, thereby equalizing their remaining budgets to the extent possible. Intuitively, we start by collecting payments from the eligible voters with the largest remaining budgets. Once their budgets reach those of other eligible voters, we start collecting payments from these voters as well, continuing until the cost of the purchase is covered.

\begin{definition}[Minimax payments]\label{def:minimax-payments}
Fix a budget level $h$ and a set of eligible payers $S\subseteq N$ whose total remaining budget at level $h$ is at least one. Let $\lambda_h\geq 0$ be the unique value satisfying
\begin{align*}
    \sum_{i\in S}\max(b_{i,h}-\lambda_h,0)=1\text{.}
\end{align*}
We charge each voter $i\in S$ the amount $p_{i,h}=\max(b_{i,h}-\lambda_h,0)$.
\end{definition}

Minimax payments constitute the unique distribution of payments that minimizes the maximum remaining budget among the eligible payers. For a candidate $c$ selected for purchase in \Cref{subsec:selection}, we use minimax payments independently at each budget level $h\geq h_1$, taking $S=\eligible_c(P[h])$.

We conclude this section by formally stating the property of minimax payments that will allow us to represent the voters' remaining budgets compactly.
This representation is a critical ingredient in computing PACT efficiently (see \Cref{sec:polynomial} for details, in particular, \Cref{subsec:budget-representation}).

\begin{lemma}[Invariance of minimax payments]\label{lem:minimax-invariance}
Increasing the remaining budgets of all eligible payers by the same amount does not change their minimax payments.
\end{lemma}

\begin{proof}
Suppose that we increase the remaining budget of each eligible voter by $\delta\geq 0$. Increasing the cutoff $\lambda_h$ by $\delta$ as well yields
\begin{align*}
    \max\{(b_{i,h}+\delta)-(\lambda_h+\delta),0\}
    =\max\{b_{i,h}-\lambda_h,0\}
    =p_{i,h}
\end{align*}
for every eligible voter $i$. Since these payments sum to one, by the uniqueness of the cutoff in \Cref{def:minimax-payments}, they constitute the minimax payments for the increased budgets.
\end{proof}

\subsection{The complete rule}\label{subsec:complete-rule}

Combining the selection procedure introduced in \Cref{subsec:selection} with minimax payments introduced in \Cref{sec:payment-methods}, we obtain the rule presented in \Cref{alg:main-rule}. Starting with an empty partial outcome, we repeatedly select and purchase candidates until no available candidate is approved by any voter. We then complete the resulting partial outcome by adding available candidates, without collecting further payments, until no candidate is available. The final set is inclusion-maximal in $\feasibles^*$ and hence belongs to $\feasibles$. If $\feasibles$ is downward closed, as in participatory budgeting with a single budget limit, this completion can be skipped, which may be desirable to avoid funding projects that no voter supports.

Recall that each purchase is associated with a refinement chain
\begin{align*}
    P_1\supsetneq P_2\supsetneq\cdots\supsetneq P_u\text{,}
    \qquad h_1\leq h_2\leq\cdots\leq h_u\text{.}
\end{align*}
Setting $h_{u+1}=+\infty$, we partition the budget levels at which the purchase is financed into intervals $[h_j,h_{j+1})$. Within each such interval, the set of eligible payers is fixed and given by $\eligible_c(P_j)$. We use minimax payments independently at every budget level within the interval.

\begin{algorithm}[t]
    \caption{\therule}
    \label{alg:main-rule}
    \begin{algorithmic}[1]
        \Require An election $(C,N,\feasibles,(A_i,\succeq_i)_{i\in N})$
        \Ensure A feasible outcome $W\in\feasibles$
        \State $W\gets\varnothing$
        \State $b_{i,h}\gets h/n$ for every $i\in N$ and $h\geq 0$
        \While{some available candidate is approved by at least one voter}
            \Statex \hspace{\algorithmicindent}\myemph{Initialization:}
            \State Find a set $P_1\subseteq C$ qualifying at the smallest possible level $h_1$
            \State $j\gets 1$
            \Statex \hspace{\algorithmicindent}\myemph{Refinement:}
            \While{some proper subset of $P_j$ qualifies at some budget level}
                \State Find a set $P_{j+1}\subsetneq P_j$ qualifying at the smallest possible level $h_{j+1}\geq h_j$
                \State $j\gets j+1$
            \EndWhile
            \State $u\gets j$, $h_{u+1}\gets+\infty$
            \State Let $c$ be the unique candidate in $P_u\cap\available(W)$
            \Statex \hspace{\algorithmicindent}\myemph{Purchase:}
            \For{$j=1,\ldots,u$}
                \State $S\gets\eligible_c(P_j)$
                \ForAll{$h\in[h_j,h_{j+1})$}
                    \State Find $\lambda_h\geq 0$ satisfying
                    $\sum_{i\in S}\max(b_{i,h}-\lambda_h,0)=1$
                    \State $b_{i,h}\gets\min(b_{i,h},\lambda_h)$ for every $i\in S$
                \EndFor
            \EndFor
            \State $W\gets W\cup\{c\}$
        \EndWhile
        \Statex \myemph{Completion:}
        \While{$\available(W)\neq\emptyset$}
            \State Choose any candidate $c\in\available(W)$
            \State $W\gets W\cup\{c\}$
        \EndWhile
        \State \Return $W$
    \end{algorithmic}
\end{algorithm}

\section{Computing \therule{} in Polynomial Time}\label{sec:polynomial}

At first sight, it is not clear how to compute \therule{} efficiently. The rule maintains a continuum of budget levels for every voter and repeatedly searches for qualifying subsets of candidates, of which there can be exponentially many. Nevertheless, the structure of the rule allows us to perform this efficiently.

\begin{theorem}\label{thm:phragmen-polynomial}
A sequence of candidates selected by \therule{} can be computed using $O(nm^4r^2)$ arithmetic operations and comparisons, where $r$ is the number of selected candidates. The implementation uses at most $\nicefrac{m(m+1)}{2}$ calls to the membership oracle for $\feasibles^*$.
\end{theorem}

To prove the theorem, we first show how to represent the budgets of the voters compactly (\Cref{subsec:budget-representation}), and efficiently update this representation following each purchase (\Cref{subsec:state-update}).
We then show how to use this representation to compute the earliest budget level at which a given candidate set qualifies (\Cref{subsec:qualification-levels}) and construct a refinement chain without explicitly examining exponentially many candidate sets (\Cref{subsec:computing-refinement}). Finally, in \Cref{subsec:computational-proof}, we combine these results to establish the claimed complexity bounds, thereby proving \Cref{thm:phragmen-polynomial}.

\subsection{Representing the Voters' Budgets}\label{subsec:budget-representation}

Recall that each candidate purchase is associated with a refinement chain, consisting of nested candidate sets and the corresponding budget levels at which these sets qualify.
After $j$ purchases, let $0=\alpha_0^j<\alpha_1^j<\cdots<\alpha_{\partitionsize}^j=+\infty$ be the distinct budget levels appearing in the refinement chains of the first $j$ purchases, together with $0$ and $+\infty$.
We define the \myemph{timeline partition} after $j$ purchases as
$    \mathcal{I}^j=\{I_0^j,\ldots,I_{\partitionsize-1}^j\}, I_q^j=[\alpha_q^j,\alpha_{q+1}^j)\text{.}
$

Whenever the partition is clear from the context, we omit the superscript from both the intervals and their boundaries. Since each refinement chain contains at most $m$ sets, and, in consequence, at most $m$ distinct budget levels, the timeline partition after $j$ purchases consists of at most $1+jm$ intervals.

\begin{figure}[!htbp]
    \centering
    \begin{tikzpicture}[x=2.35cm,y=1.05cm,font=\small]
        \foreach \x in {1,1.5,2,3}{
            \draw[gray!65,densely dashed] (\x,0.35)--(\x,5.8);
        }

        \filldraw[fill=blue!5,draw=black!55]
            (0,5.05) rectangle (4.2,5.65);
        \node[anchor=east] at (0,5.35) {$\mathcal{I}^0$};
        \node at (2.1,5.35) {$I_0^0$};
        \draw[-{Stealth[length=1.8mm]},black!55]
            (4.2,5.35)--(4.4,5.35);

        \filldraw[fill=black!4,draw=black!55]
            (0,3.85) rectangle (1,4.85);
        \filldraw[fill=blue!10,draw=black!55]
            (1,3.85) rectangle (1.5,4.85);
        \filldraw[fill=blue!10,draw=black!55]
            (1.5,3.85) rectangle (4.2,4.85);

        \node[anchor=east] at (0,4.35) {purchase of $a$};
        \node[font=\footnotesize] at (0.5,4.35) {No payment};
        \node[align=center,font=\scriptsize] at (1.25,4.35)
            {$\{a,b\}$\\$\{1,2,3\}$};
        \node[align=center,font=\scriptsize] at (2.85,4.35)
            {$\{a\}$\\$\{1,2\}$};
        \draw[-{Stealth[length=1.8mm]},black!55]
            (4.2,4.35)--(4.4,4.35);

        \filldraw[fill=blue!5,draw=black!55]
            (0,2.95) rectangle (1,3.55);
        \filldraw[fill=blue!5,draw=black!55]
            (1,2.95) rectangle (1.5,3.55);
        \filldraw[fill=blue!5,draw=black!55]
            (1.5,2.95) rectangle (4.2,3.55);

        \node[anchor=east] at (0,3.25) {$\mathcal{I}^1$};
        \node at (0.5,3.25) {$I_0^1$};
        \node at (1.25,3.25) {$I_1^1$};
        \node at (2.85,3.25) {$I_2^1$};
        \draw[-{Stealth[length=1.8mm]},black!55]
            (4.2,3.25)--(4.4,3.25);

        \filldraw[fill=black!4,draw=black!55]
            (0,1.75) rectangle (2,2.75);
        \filldraw[fill=green!12!black!8,draw=black!55]
            (2,1.75) rectangle (3,2.75);
        \filldraw[fill=green!12!black!8,draw=black!55]
            (3,1.75) rectangle (4.2,2.75);

        \node[anchor=east] at (0,2.25) {purchase of $b$};
        \node[font=\footnotesize] at (1,2.25) {No payment};
        \node[align=center,font=\scriptsize] at (2.5,2.25)
            {$\{a,b\}$\\$\{1,2,3\}$};
        \node[align=center,font=\scriptsize] at (3.6,2.25)
            {$\{b\}$\\$\{3\}$};
        \draw[-{Stealth[length=1.8mm]},black!55]
            (4.2,2.25)--(4.4,2.25);

        \foreach \a/\b/\lab in {
            0/1/{I_0^2},
            1/1.5/{I_1^2},
            1.5/2/{I_2^2},
            2/3/{I_3^2},
            3/4.2/{I_4^2}
        }{
            \filldraw[fill=blue!5,draw=black!55]
                (\a,0.75) rectangle (\b,1.35);
            \node[font=\scriptsize] at ({(\a+\b)/2},1.05) {$\lab$};
        }
        \node[anchor=east] at (0,1.05) {$\mathcal{I}^2$};
        \draw[-{Stealth[length=1.8mm]},black!55]
            (4.2,1.05)--(4.4,1.05);

        \foreach \x/\lab in {0/0,1/1,1.5/{3/2},2/2,3/3}{
            \node[anchor=north] at (\x,0.35) {$\lab$};
        }
        \node[anchor=north] at (2.1,0.05) {timeline};
    \end{tikzpicture}
    \caption{Evolution of the timeline partition in \Cref{ex:multiwallet-intuition}, assuming that both candidates can be selected together. Starting from the initial partition $\mathcal{I}^0$, the purchase of $a$ induces the partition $\mathcal{I}^1$, and the purchase of $b$ further refines it to $\mathcal{I}^2$. In each purchase row, the upper and lower entries in an active cell give the candidate set and the corresponding set of eligible payers, respectively. The rightmost cells extend to infinity.}
    \label{fig:timeline-partition}
\end{figure}
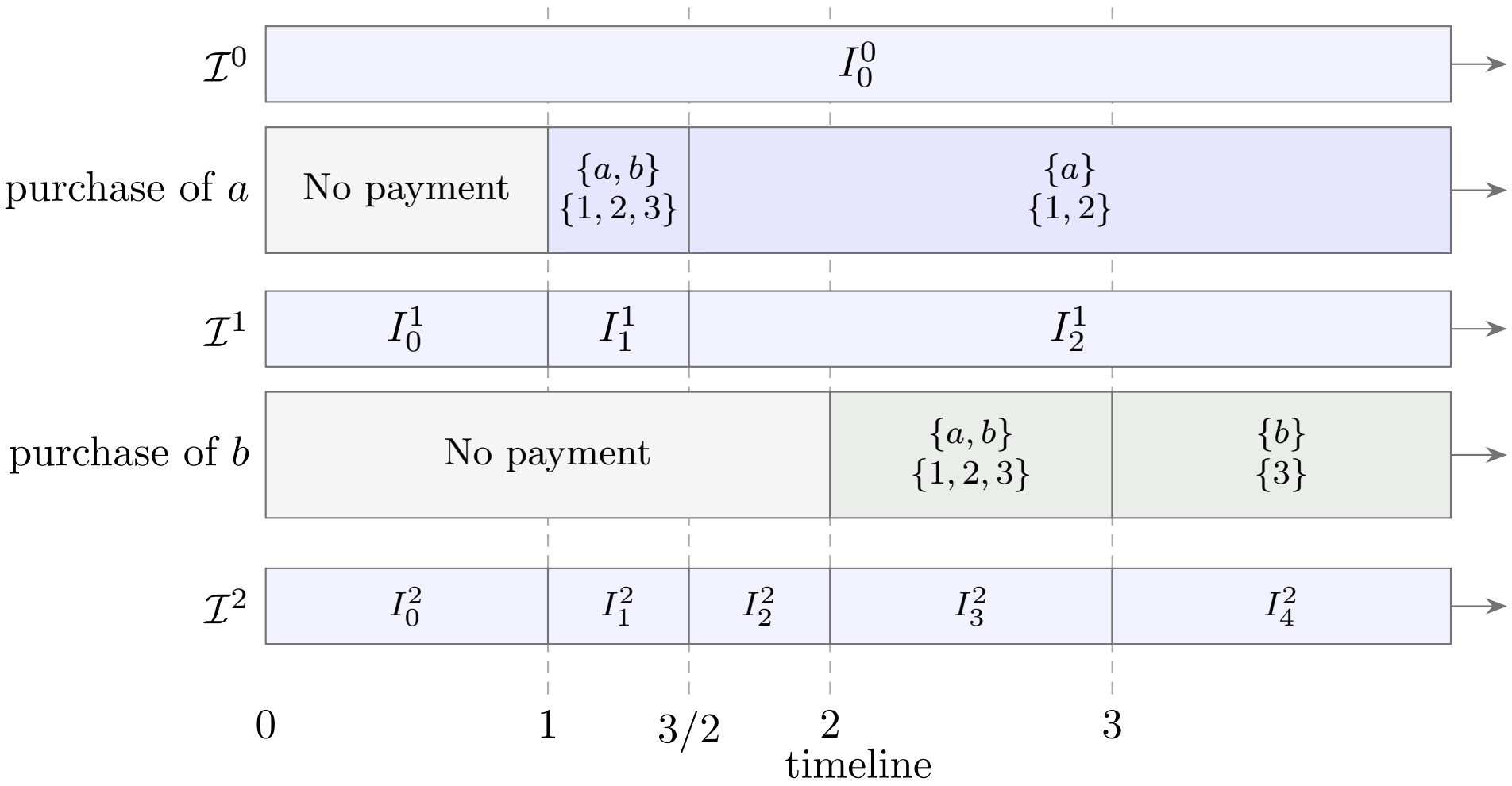

By construction, within each interval of the timeline partition, every previous purchase either has a fixed set of eligible payers or is not financed at all. \Cref{fig:timeline-partition} illustrates the evolution of the timeline partition in \Cref{ex:multiwallet-intuition}.

We move on to explain how to represent the remaining budgets of the voters compactly. The key observation is that, due to the invariance of minimax payments (\Cref{lem:minimax-invariance}), the cumulative payments of each voter are constant within each interval of the timeline partition.
Thus, within such an interval, the voter's remaining budget increases linearly with $h$, and a single number is enough to represent her entire continuum of budgets.

\begin{lemma}\label[lemma]{clm:balance-representation}
After $j$ purchases, for each interval $I_q$ of the timeline partition $\mathcal{I}^j$ and each voter $i$, there exists a value $\ell_{i,q}$ such that
\begin{align*}
    \ell_{i,q}=\frac{h}{n}-b_{i,h}
    \qquad\text{for every }h\in I_q\text{.}
\end{align*}
\end{lemma}

\begin{proof}
Fix two budget levels $h\leq g$ belonging to the same interval of $\mathcal{I}^j$. Initially, the budgets of every voter at these two levels differ by $(g-h)/n$. By construction of the timeline partition, each of the first $j$ purchases either collects no payments at either level or has the same set of eligible payers at both levels. Hence, by successive applications of \Cref{lem:minimax-invariance}, each purchase induces identical payments at these two levels, preserving the difference between the remaining budgets.
Therefore,
$
b_{i,g}-b_{i,h}=\frac{g-h}{n},
$
and hence
$
\frac{h}{n}-b_{i,h}
=
\frac{g}{n}-b_{i,g}.
$
Thus, $\frac{h}{n}-b_{i,h}$ is constant throughout $I_q$; we denote this common value by $\ell_{i,q}$.
\end{proof}

Thus, to represent the remaining budgets of the voters, it suffices to store $\ell_{i,q}$ for each voter $i$ and each interval $I_q$ of the timeline partition.
We represent the timeline partition by the sorted vector of its boundaries $(\alpha_0,\ldots,\alpha_{\partitionsize})$ and store the cumulative payments in an array indexed by voters and intervals. Initially, the timeline partition consists of a single interval $[0,+\infty)$, and all cumulative payments are zero.

\subsection{Updating Budgets and the Timeline Partition}\label{subsec:state-update}

We now explain how to update the timeline partition and the corresponding cumulative payments given the budget levels in the refinement chain of a purchase and the corresponding sets of eligible payers. We first consider the update on a single interval.

Since at each budget level all voters initially have the same budget, minimizing the largest remaining budget among the eligible payers is equivalent to (recall \Cref{clm:balance-representation}) maximizing their smallest cumulative payment. Consequently, each purchase introduces at most one new distinct value of cumulative payments within a fixed interval of the timeline partition. Since initially all cumulative payments are zero, after $j$ purchases there are at most $j+1$ distinct values of cumulative payments within each interval, i.e., at most that many different numerical values among $\{\ell_{i,q}: i\in N\}.$

We exploit this observation to compute minimax payments efficiently. We first determine the payments that would result from equalizing the cumulative payments of all eligible voters. If this requires negative payments from some voters, we exclude the voters with the highest cumulative payment from the tentative set of contributing voters and repeat the procedure. Since each such exclusion eliminates a distinct value of cumulative payments, the number of iterations is bounded by the number of previous purchases plus one.

\begin{lemma}\label{lem:computing-minimax-payments}
Given the cumulative payments of the voters within an interval $I_q$ after $j$ purchases and the set $S$ of eligible payers for a purchase financed throughout $I_q$, we can compute the updated cumulative payments using $O(n(j+1))$ arithmetic operations and comparisons.
\end{lemma}

\begin{proof}
Recall that $
b_{i,h}=\frac hn-\ell_{i,q}.
$
After minimax payment, the remaining budget is
$
\min\{b_{i,h},\lambda_h\},
$
so the updated cumulative payment is
\[
\frac hn-\min\{b_{i,h},\lambda_h\}
=\max\left\{\ell_{i,q},\frac hn-\lambda_h\right\}.
\]
We set \(z=h/n-\lambda_h\). Therefore, the updated cumulative payment of each eligible voter $i\in S$ is $\max\{\ell_{i,q},z\}$, where $z$ is the unique value satisfying
\begin{equation}\label{eq:zeta}
    \sum_{i\in S}\max\{z-\ell_{i,q},0\}=1\text{.}
\end{equation}

To determine $z$, we start with the tentative set of contributing voters $T=S$. If the voters in $T$ were to cover the entire cost of the purchase and reach the same cumulative payment, this payment would be
\begin{equation}
\label{eq:zetat}
    z_T=\frac{1+\sum_{i\in T}\ell_{i,q}}{|T|}\text{.}
\end{equation}
Note that
\begin{equation*}
    \sum_{i\in S}\max\{z_T-\ell_{i,q},0\}\geq\sum_{i\in T}(z_T-\ell_{i,q})=1\text{,}
\end{equation*}
and hence $z_T\geq z$. Thus, no voter whose cumulative payment exceeds $z_T$ can contribute towards the purchase.

If there are voters in $T$ whose cumulative payments exceed $z_T$, we remove from $T$ all voters with the highest cumulative payment and recompute $z_T$. We repeat this procedure until no voter in $T$ has a cumulative payment exceeding $z_T$. At this point, all voters in $T$ have nonnegative contributions, and none of the previously removed voters can contribute towards the purchase. Thus, $z_T$ satisfies \Cref{eq:zeta}, hence $z_T=z$ by uniqueness, and we update the cumulative payments accordingly.

Each iteration requires $O(n)$ operations and, except for the last iteration, eliminates one distinct value of cumulative payments from $T$. Since there are at most $j+1$ such values, the entire procedure, including updating the cumulative payments, requires $O(n(j+1))$ operations.
\end{proof}

To update the entire timeline partition,
we merge the sorted vector of boundaries of \(\mathcal I^j\) with the budget levels in the refinement chain of the new purchase,
discarding duplicates.

Each resulting interval is contained in an interval of $\mathcal I^j$, so we first copy the cumulative payments stored for that old interval. The budget levels in the refinement chain divide the part of the timeline where the new purchase is financed into intervals on each of which its set of eligible payers is fixed. We therefore apply \Cref{lem:computing-minimax-payments} once to each interval of the merged partition on which the purchase is financed, using the set of eligible payers corresponding to the most recently encountered budget level in the refinement chain.
Since merging requires $O(\partitionsize+m)$ operations and produces at most $\partitionsize+m$ intervals, we obtain the following result.

\begin{corollary}\label{lem:updating-state}
Given the timeline partition $\mathcal{I}^j$ consisting of $\partitionsize$ intervals, the corresponding array of cumulative payments, and a refinement chain for the next purchase together with the corresponding sets of eligible payers, we can compute $\mathcal{I}^{j+1}$ and the updated array of cumulative payments using $O(n(j+1)(\partitionsize+m))$ arithmetic operations and comparisons.
\end{corollary}

Consequently, the compact representation from \cref{subsec:budget-representation} can itself be updated efficiently after every purchase.

\subsection{Computing Qualification Levels}\label{subsec:qualification-levels}

We now explain how to determine the earliest budget level at which a given set of candidates qualifies. By \Cref{clm:balance-representation}, within each interval of the timeline partition, the combined remaining budget of a set of voters $S$ increases linearly with the budget level. Indeed, for every $h\in I_q$, we have
\begin{align*}
    \sum_{i\in S}b_{i,h}=\frac{|S|h}{n}-\sum_{i\in S}\ell_{i,q}\text{.}
\end{align*}
Thus, given a number of voters $s>0$ whose total cumulative payment within an interval is $\ell$, we define the local affordability threshold as
\begin{align*}
    t_{\min}(s,\ell)=\frac{n(1+\ell)}{s}\text{.}
\end{align*}
Note that \(S\) can afford the purchase exactly when its combined remaining budget is at least one, i.e.,
\[
\frac{|S|h}{n}-\sum_{i\in S}\ell_{i,q}\ge1,
\]
which is equivalent to \(h\ge t_{\min}(|S|,\sum_{i\in S}\ell_{i,q})\).
Therefore, within an interval $I_q$, the voters from a nonempty set $S$ can afford a purchase at precisely those budget levels $h$ for which $h\geq t_{\min}(|S|,\sum_{i\in S}\ell_{i,q})$.

The threshold above applies only within a single interval. We now compute the point from which affordability holds permanently across all subsequent intervals.
Let $\tau(S)$ denote the earliest budget level from which the voters in $S$ can afford a purchase at every subsequent budget level, with $\tau(S)=+\infty$ if no such level exists. To determine $\tau(S)$, we inspect the intervals of the timeline partition from right to left, looking for the rightmost one in which affordability is violated.

\begin{lemma}\label{lem:computing-affordability-threshold}
Given the timeline partition consisting of $\partitionsize$ intervals, the size of a set of voters $S$, and the sums $\sum_{i\in S}\ell_{i,q}$ for each interval $I_q$, we can compute $\tau(S)$ using $O(\partitionsize)$ arithmetic operations and comparisons.
\end{lemma}

\begin{proof}
If $S=\emptyset$, we have $\tau(S)=+\infty$. Otherwise, we inspect the intervals $I_q=[\alpha_q,\alpha_{q+1})$ in decreasing order of $q$.
At every step, all intervals to the right of the current one have already been shown to be affordable throughout. Hence, the first interval that is not fully affordable determines the point from which affordability holds permanently.
For each interval, we compute the local affordability threshold
\begin{align*}
    t=t_{\min}\left(|S|,\sum_{i\in S}\ell_{i,q}\right)
\end{align*}
and distinguish three cases:
\begin{itemize}
    \item If $t\leq\alpha_q$: the voters in $S$ can afford a purchase throughout the entire interval, so we proceed to the preceding interval without yet determining $\tau(S)$ as we have not found where permanent affordability begins;
    \item If $\alpha_q<t<\alpha_{q+1}$: the voters in $S$ can afford a purchase from level $t$ onwards within the interval, so we return $\tau(S)=t$;
    \item If $t\geq\alpha_{q+1}$: the voters in $S$ cannot afford a purchase anywhere within the interval, but, all later intervals are already known to be affordable, so we return $\tau(S)=\alpha_{q+1}$.
\end{itemize}
The correctness of the procedure follows from the fact that, when inspecting an interval, we have already established affordability throughout all subsequent intervals. Moreover, since $t_{\min}(s,\ell)>0$ and $\alpha_0=0$, the first case cannot occur for \(I_0\); hence one of the other two cases applies and the procedure necessarily terminates.
Therefore, processing each interval requires a constant number of operations, and, since we inspect at most $\partitionsize$ intervals, the claimed complexity bounds follow.\looseness-1
\end{proof}

\Cref{lem:computing-affordability-threshold} identifies the earliest budget level from which a fixed set of voters can afford a purchase at every subsequent level.
Recall that a candidate set $P$ qualifies at level $h$ if it contains at least one available candidate and each of its available candidates is affordable at level $h$ and every subsequent level.
To test whether a candidate set $P$ qualifies, we apply \Cref{lem:computing-affordability-threshold} to the voters eligible to pay for each available candidate in $P$.
We therefore define the qualification level of $P$ as
\begin{align*}
    H(P)=\max_{c\in P\cap\available(W)}\tau(\eligible_c(P))\text{,}
\end{align*}
with $H(P)=+\infty$ whenever $P\cap\available(W)=\emptyset$. Thus, a candidate set $P$ qualifies at level $h$ exactly when $h\geq H(P)$.

\subsection{Computing Refinement Chains}\label{subsec:computing-refinement}

Having established how to compute the qualification level of a given candidate set, we now turn to constructing a refinement chain. The main difficulty lies in finding an earliest qualifying subset of a given set of candidates, as there may be exponentially many subsets to consider. We first develop an efficient procedure for solving this problem and then explain how to use it for both initialization and subsequent refinements.

The key observation is that if an available candidate $c\in P$ attains the qualification level of $P$,
then removing other candidates from $P$ while retaining $c$ cannot decrease the qualification level.
Indeed, if $\tau(\eligible_c(P))=H(P)$, then for every $R\subseteq P$ containing $c$, eligibility monotonicity (\Cref{thm:elig-monotone}) implies
\begin{equation}\label{eq:deletion-bound}
    H(R)\geq\tau(\eligible_c(R))\geq\tau(\eligible_c(P))=H(P)\text{.}
\end{equation}
Thus, in searching for a subset qualifying earlier than $P$, we can restrict our attention to subsets of $P\setminus\{c\}$.

This observation leads to a simple procedure for finding an earliest qualifying subset, presented in \Cref{alg:earliest-qualifying-subset}. Starting with the given candidate set,
we repeatedly compute the qualification level $H(P)$ and remove an available candidate $c$ with $\tau(\eligible_c(P))=H(P).$
We stop when no available candidate remains.
Among the examined sets that do qualify, we return the one with the smallest value of $H(P)$, that is, the set that qualifies earliest.
The following lemma establishes the correctness and running time of \Cref{alg:earliest-qualifying-subset}.

\begin{algorithm}[tbp]
    \caption{Finding an earliest qualifying subset}
    \label{alg:earliest-qualifying-subset}
    \begin{algorithmic}[1]
        \Require A set $E\subseteq C$
        \Ensure An earliest qualifying subset and its level, or $(\emptyset,+\infty)$
        \State $P\gets E$, $R\gets\emptyset$, $h^*\gets+\infty$
        \While{$P\cap\available(W)\neq\emptyset$}
            \State Compute $H(P)$
            \If{$H(P)<h^*$}
                \State $R\gets P$, $h^*\gets H(P)$
            \EndIf
            \State Choose $c\in P\cap\available(W)$ with $\tau(\eligible_c(P))=H(P)$
            \State $P\gets P\setminus\{c\}$
        \EndWhile
        \State \Return $(R,h^*)$
    \end{algorithmic}
\end{algorithm}

\begin{lemma}\label[lemma]{clm:qualifying-subset}
Given a candidate set $E\subseteq C$, the timeline partition $\mathcal{I}^j$ consisting of $\partitionsize$ intervals, and the corresponding array of cumulative payments, we can find an earliest qualifying subset of $E$ and its qualification level, or establish that no such subset exists, using $O(nm(\partitionsize+m))$ arithmetic operations and comparisons.
\end{lemma}

\begin{proof}
We first establish the correctness of \Cref{alg:earliest-qualifying-subset}. Consider any qualifying subset $Q\subseteq E$ and the first iteration in which a candidate $c\in Q$ is deleted. Such an iteration exists since every qualifying set contains an available candidate. Immediately before this deletion, no candidate from $Q$ has yet been deleted, and hence we have $Q\subseteq P$. By \Cref{eq:deletion-bound}, $H(P)\leq H(Q)$. Thus, a set qualifying no later than $Q$ is examined. Since this holds for every qualifying subset of $E$, the procedure returns an earliest qualifying subset whenever one exists. Otherwise, all examined sets have infinite qualification levels, and the procedure returns $(\emptyset,+\infty)$.

To compute $H(P)$ efficiently, for each available candidate $c$ in the currently considered set $P$, we maintain the set of eligible payers $S_c=\eligible_c(P)$, together with the information required by \Cref{lem:computing-affordability-threshold} to compute $\tau(S_c)$: its size and the sums
$
    \sigma_{c,q}=\sum_{i\in S_c}\ell_{i,q}, \text{for }q=0,\ldots,\partitionsize-1\text{.}
$

Initializing the sets $S_c$ by inspecting the preferences of each voter separately for each available candidate requires $O(nm^2)$ operations. Computing all the sums \(\sigma_{c,q}\) requires \(O(nmK)\) operations. Given these sums, \Cref{lem:computing-affordability-threshold} computes all thresholds \(\tau(S_c)\) in \(O(mK)\) operations. Thus, the total cost of this initialization is \(O(nm(K+m))\).
When deleting a candidate $d$ from $P$, we remove from each remaining set $S_c$ precisely those voters who strictly prefer $d$ to $c$. Identifying these voters requires $O(nm)$ operations per deletion and hence $O(nm^2)$ operations throughout.

Whenever a voter $i$ is removed from $S_c$, we decrease its size by one and subtract $\ell_{i,q}$ from $\sigma_{c,q}$ for each interval $I_q$. Each voter can be removed from $S_c$ at most once for each candidate $c$, so there are at most $nm$ voter removals in total. Each such removal requires updating the $K$ sums $\sigma_{c,q}$. Moreover, whenever $S_c$ changes, its threshold $\tau(S_c)$ can be recomputed in $O(K)$ operations by \Cref{lem:computing-affordability-threshold}. Hence, maintaining the sums and thresholds requires $O(nmK)$ operations in total.

Finally, computing $H(P)$ from the maintained thresholds, recording the best qualifying set, and choosing a candidate to delete requires $O(m)$ operations per iteration, and hence $O(m^2)$ operations in total. Summing these bounds, the overall number of operations is
$O(nm^2+nm\partitionsize+m^2)=O(nm(\partitionsize+m)).
$\end{proof}

We can now use \Cref{alg:earliest-qualifying-subset} to construct a refinement chain. For initialization, we simply apply the procedure to $E=C$. To obtain the next element of the refinement chain from a set $P_j$, we apply the procedure to every set $P_j\setminus\{c\}$, where $c\in P_j$ and $(P_j\setminus\{c\})\cap\available(W)\neq\emptyset$. Since every qualifying proper subset of $P_j$ is contained in at least one such set, selecting the returned set with the smallest finite qualification level yields the desired refinement. If none of these applications returns a qualifying set, the refinement chain ends.
The following lemma bounds the complexity of constructing the entire refinement chain in this way.

\begin{lemma}\label{lem:computing-refinement-chain}
Given the timeline partition $\mathcal{I}^j$ consisting of $\partitionsize$ intervals and the corresponding array of cumulative payments, we can compute a refinement chain and the corresponding sets of eligible payers for the selected candidate, or establish that no such chain exists, using $O(nm^3(\partitionsize+m))$ arithmetic operations and comparisons.
\end{lemma}

\begin{proof}
Initialization requires one application of \Cref{alg:earliest-qualifying-subset}, with $E=C$.
For each subsequent refinement, given a set $P_j$, we apply the algorithm to at most $|P_j|\le m$ sets of the form $P_j\setminus\{c\}$.
Since every refinement strictly decreases the candidate set, i.e., $|P_{j+1}| < |P_j|$, the chain contains at most $m$ sets. Hence, including the final step establishing that no further refinement exists, its construction requires $O(m^2)$ applications of \Cref{alg:earliest-qualifying-subset}.

Once the chain is constructed, its final set determines the unique candidate \(c\) to be purchased. For each set \(P_j\) in the chain, determining \(\eligible_c(P_j)\) requires \(O(nm)\) operations, and hence \(O(nm^2)\) operations over the entire chain.

Combining these bounds with \Cref{clm:qualifying-subset}, the overall number of operations is
$    O(m^2\cdot nm(\partitionsize+m)+nm^2)=O(nm^3(\partitionsize+m)).
$\end{proof}

\subsection{Putting the Running-Time Bounds Together}
\label{subsec:computational-proof}
By \Cref{lem:computing-refinement-chain}, constructing a refinement chain and determining the corresponding sets of eligible payers for the next purchase requires $O(nm^3(\partitionsize+m))$ operations. By \Cref{lem:updating-state}, updating the timeline partition and the array of cumulative payments requires $O(n(j+1)(\partitionsize+m))$ operations.
Since $j+1\leq m$, the latter is dominated by the former.
Finally, since after $j$ purchases $K\le 1+jm$, we have $K+m=O(m(j+1))$. Therefore,
performing the $(j+1)$-st purchase requires
$O(nm^4(j+1))
$
operations. Summing over all $r$ purchases, we obtain
\begin{equation*}
    O\left(\sum_{j=0}^{r-1}nm^4(j+1)\right)=O(nm^4r^2)\text{.}
\end{equation*}

We now account for the oracle calls. Computing $\available(W)$ requires at most $m-|W|$ calls to the membership oracle for $\feasibles^*$, since for each candidate $c\notin W$ we need to determine whether adding $c$ keeps the partial outcome extendable. Since the set of available candidates remains unchanged throughout the construction of a refinement chain, we compute it only once for each partial outcome. As each purchase and each addition during the completion phase increases the size of the partial outcome by one, it suffices to compute $\available(W)$ for at most one partial outcome of each size $j=0,\ldots,m-1$. Therefore, the total number of calls to the membership oracle for $\feasibles^*$ is at most $\sum_{j=0}^{m-1}(m-j)=\frac{m(m+1)}{2}.$

Finally, we show that all numerical values involved in the procedure have polynomial encoding length. Initially, all cumulative payments are zero. By \Cref{eq:zetat}, each purchase increases the common denominator of the cumulative payments within an interval by a factor of at most $n$,
while subdividing an interval preserves these payments. Hence, after $r$ purchases, the cumulative payments within each interval admit a common denominator of at most $n^r$. Computing a local affordability threshold introduces at most one additional factor of $n$ into the denominator.
Since cumulative payments are bounded by $r$ and finite affordability thresholds by $n(r+1)$, all numbers used by the procedure have polynomial encoding length.

\section{Proportionality Guarantee}\label{sec:prop}
 
In this section, we prove our main proportionality guarantee. To this end, we introduce the notion of \emph{sequential proportionality}, which specifies how solid coalitions should be represented
throughout the selection process. We will show that this condition is sufficient to guarantee IPSC  (\Cref{thm:ipsc-sufficient}), and that \therule{} is sequentially proportional (\Cref{thm:therule-sequentially-proportional}). Together, these results imply the following theorem.
 
\begin{theorem}
\label{thm:main-prop}
\therule{} satisfies IPSC.
\end{theorem}
 
We start by defining \emph{sequential proportionality}. 
The condition underlying sequential proportionality was used
by \citet[Lemma~1]{kwa-pap-sko:scr-and-general-constraints}
to establish GPSC under matroid constraints for SCR. We show that
this condition is sufficient to guarantee IPSC under arbitrary feasibility
constraints.
Consider a sequence in which candidates are selected one at a
time, and let $W_t$ denote the partial outcome after the first
$t$ selections. Intuitively, sequential proportionality requires that, after
each selection, every solid coalition $(S,X)$ that had an available
candidate in $X$ immediately before this selection is sufficiently
represented in the resulting partial outcome.
 
\begin{definition}[Sequential proportionality]\label{def:seq-proportionality}
Consider a sequence $\emptyset = W_0 \subset \cdots \subset W_r$ in $\feasibles^*$ with $|W_t|=t$ for all $t$, $W_r \in \feasibles$, and $\available(W_r) \cap \bigl(\bigcup_{i \in N} A_i\bigr) = \emptyset$.
We call the sequence \myemph{sequentially proportional} if for each $t \in \{1, \ldots, r\}$ and every solid coalition $(S, X)$ such that $X \cap \available(W_{t-1}) \neq \emptyset$ we have
\begin{equation}\label{eq:sequential-proporitonality}
    \frac{|S|}{|W_t \cap \periph_S(X)| + 1} \leq \frac{n}{t+1}.
\end{equation}
\end{definition}
 
In other words, sequential proportionality requires that, for every positive integer $\ell$, a solid
coalition $(S,X)$ with $|S| > \ell\cdot n/(t+1)$ that has
an available candidate in $X$ immediately before the $t$-th
selection has at least $\ell$ candidates from its periphery that
have been selected by the end of this step.
This notion together with the following result allows us to establish IPSC by only examining
the representation of solid coalitions at each step of the
selection process.
 
\begin{theorem}\label{thm:ipsc-sufficient}
Any sequentially proportional sequence ends in an outcome satisfying IPSC.
\end{theorem}
 
\begin{proof}
Suppose that $W_r$ fails IPSC. 
Then there is a solid coalition $(S, X)$ such that for every $T \subseteq W_r \setminus \periph_S(X)$ with $|T| \leq (|W_r \cap \periph_S(X)| + 1)\,\nicefrac{n - |S|}{|S|}$ we have
\begin{equation}\label{eq:aux2}
X \cap \available(T \cup (W_r \cap \periph_S(X))) \neq \emptyset \text{.}
\end{equation}
 
Taking $T=\emptyset$ in~\eqref{eq:aux2} and using downward closure of $\feasibles^*$ gives $X \cap \available(W_0) \neq \emptyset$. Since every voter in $S$ approves every candidate in $X$, the terminal condition gives $X \cap \available(W_r) = \emptyset$. Let $t$ be the first step at which $X \cap \available(W_t) = \emptyset$. Then $X \cap \available(W_{t-1}) \neq \emptyset$.
 
Set $T = W_t \setminus \periph_S(X)$. Since $W_t \subseteq T \cup (W_r \cap \periph_S(X))$, downward closure of $\feasibles^*$ implies $X \cap \available(T \cup (W_r \cap \periph_S(X))) = \emptyset$. Thus~\eqref{eq:aux2} forces
\[
    |W_t \setminus \periph_S(X)|
    > (|W_r \cap \periph_S(X)| + 1) \frac{n-|S|}{|S|}
    \geq (|W_t \cap \periph_S(X)| + 1) \frac{n-|S|}{|S|}.
\]
Using $|W_t|=t$ gives $|S|/(|W_t \cap \periph_S(X)| + 1) > n/(t+1)$, contradicting~\eqref{eq:sequential-proporitonality}.
\end{proof}
 
It remains to show that the sequence of candidates selected by PACT
is sequentially proportional.
Fix an execution of PACT, and let $W_0,\ldots,W_r$ denote
the sequence of partial outcomes it produces, including the
completion phase. For each purchase $t$, let $c_t$ denote
the candidate purchased at this step, so that
$W_t=W_{t-1}\cup\{c_t\}$.
We introduce the following technical lemma, which describes
how the payment mechanism of \therule{} prevents members
of an underrepresented solid coalition from paying for
candidates outside its periphery.
Specifically, consider a solid coalition $(S,X)$ that still
has an available candidate in $X$ immediately before purchase
$t$. Suppose that, at budget level $h$, the coalition would
have more than one monetary unit left even if it had paid
the full cost of every candidate from its periphery selected
so far. Then \therule{} finances purchase $t$ at level $h$,
and members of $S$ contribute at this level only if the
purchased candidate belongs to their periphery.
 
\begin{lemma}[Payment protection]\label{thm:protection}
Fix a purchase $t$, a budget level $h > 0$, and a solid coalition $(S,X)$. If
\[
	X \cap \available(W_{t-1}) \neq \emptyset
	\quad\text{ and }\quad
	\frac{|S|}{|W_{t-1} \cap \periph_S(X)| + 1}>\frac{n}{h}
\]
then the purchase of $c_t$ is financed at budget level $h$, and voters in $S$ contribute at this level only if $c_t \in \periph_S(X)$.
\end{lemma}
 
\begin{proof} We prove the lemma by induction on the purchase index $t$. Fix a purchase $t$, a budget level $h$, and a coalition $(S,X)$ satisfying the assumptions in the statement.
We will show that the purchase is financed at level $h$ and voters in $S$ contribute at this level only if $c_t \in \periph_S(X)$. Assume that this induction statement holds at every earlier purchase $u<t$, for every level, and every solid coalition satisfying the corresponding two assumptions at purchase $u$.
 
First, fix an arbitrary budget level $h'\ge h$, and choose some $x \in X \cap \available(W_{t-1})$. By downward closure of $\feasibles^*$, $x$ was also available before every earlier purchase $u<t$. Moreover, it holds that
\[
	\frac{|S|}{|W_{u-1} \cap \periph_S(X)| + 1}
	\geq \frac{|S|}{|W_{t-1} \cap \periph_S(X)| + 1}
	> \frac{n}{h}
	\geq \frac{n}{h'}
\]
Thus $(S,X)$ satisfies both assumptions of the induction statement for budget level $h'$ at every earlier purchase $u<t$, so the induction hypothesis applies. Therefore voters in $S$ could have contributed at level $h'$ only at earlier purchases of candidates from $\periph_S(X)$, so they collectively spent at most $|W_{t-1} \cap \periph_S(X)|$ at level $h'$ before purchase $t$. Since voters in $S$ started with total budget $|S| \cdot h'/n$, their remaining budget satisfies
\[
    \sum_{i\in S}b_{i,h'}
    \ge |S| \cdot \frac{h'}{n}-|W_{t-1} \cap \periph_S(X)|
    >1,
\]
where the strict inequality follows from $|S|h/n>|W_{t-1} \cap \periph_S(X)|+1$ and $h'\ge h$.
 
Now fix any $y\in X$. It holds that $S \subseteq \eligible_y(X)$. Therefore,
\[
    \sum_{i\in\eligible_y(X)}b_{i,h'}
    \ge \sum_{i\in S}b_{i,h'}
    >1,
\]
so $y$ is $(X,h')$-affordable. Since this holds for every $y \in X$ and every $h'\ge h$, and $X$ contains an available candidate, $X$ qualifies at level $h$. Hence some qualifying set exists at level $h$, so the minimum qualifying level selected by the rule is at most $h$. The rule therefore records a set with level at most $h$, and we charge voters at level $h$.
 
It remains to prove that voters in $S$ pay for $c_t$ at level $h$ only if $c_t \in \periph_S(X)$. Assume that some voter $i \in S$ paid for $c_t$, so $i \in \eligible_{c_t}(P[h])$. Towards a contradiction, assume that $c_t \notin \periph_S(X)$, which by definition means that $X \succ_i c_t$. On the other hand, $i \in \eligible_{c_t}(P[h])$ means that $c_t \succeq_i C \setminus P[h]$. Combining these two gives us $X \succ_i C \setminus P[h]$, which can only hold if $X \subseteq P[h]$. Moreover, $c_t \in P[h]$, but $c_t \notin \periph_S(X) \supseteq X$, meaning that $X \subsetneq P[h]$.
 
We have already shown that $X$ qualifies at level $h$. This means that $P[h]$ has a proper subset that also qualifies at level $h$. In that case, the refinement cannot stop at $P[h]$, and the refinement procedure would continue to another set with level at most $h$. This contradicts the definition of $P[h]$ as the last set in the refinement chain whose level is at most $h$, concluding the proof.
\end{proof}

We now apply \Cref{thm:protection} to show that
every sequence of partial outcomes produced by \therule{}
is sequentially proportional. Together with
\Cref{thm:ipsc-sufficient}, this establishes our main
proportionality guarantee.\looseness-1
 
\begin{theorem}\label{thm:therule-sequentially-proportional}
The sequence in which \therule{} selects the candidates is sequentially proportional.
\end{theorem}
 
\begin{proof}
Under \therule{}, when purchases end, no voter approves any available candidate. By downward closure of $\feasibles^*$, no candidate can become available during completion. Thus the final outcome $W_r \in \feasibles$ satisfies the terminal condition.
 
Since every candidate in $X$ is approved by all members
of a solid coalition $(S,X)$, the condition
$X\cap\available(W_{t-1})\neq\emptyset$ can only hold
during the purchase phase. It therefore suffices to verify
\eqref{eq:sequential-proporitonality} at each step $t$
at which \therule{} purchases a candidate.
Suppose that at some purchase $t \in \{1, \ldots, r\}$ a solid coalition $(S, X)$ satisfies
\[
	X \cap \available(W_{t-1}) \neq \emptyset
	\quad\text{ and}\quad
	\frac{|S|}{|W_t \cap \periph_S(X)| + 1} > \frac{n}{t+1}.
\]
For every $u \in \{1,\ldots,t\}$, we have $\available(W_{t-1}) \subseteq \available(W_{u-1})$ and $W_{u-1} \subseteq W_t$. Thus \Cref{thm:protection} applies to $h=t+1$ at each of the first $t$ purchases. 
Consequently, each of these purchases is financed at
level $h=t+1$, and the voters in $N\setminus S$ pay
the full cost of every candidate in
$W_t\setminus\periph_S(X)$ at this level.
Their initial budget therefore satisfies
\[
    (n-|S|)\frac{t+1}{n} \geq t - |W_t \cap \periph_S(X)|.
\]
Rearranging gives $\frac{|S|}{|W_t \cap \periph_S(X)| + 1} \leq \frac{n}{t+1}$, a contradiction.
\end{proof}
 
We conclude by noting that the arguments in this section do not rely on minimax payments.\looseness-1
 
\section{Participatory Budgeting}\label{sec:pb}
 
In participatory budgeting (PB), each candidate $c\in C$ has a positive cost, $\cost(c)>0$. For a set of candidates $P\subseteq C$, we write $\cost(P)=\sum_{c\in P}\cost(c)$. \therule{} extends naturally to this setting: in the affordability tests and payment calculations specified in \Cref{def:affordability,def:minimax-payments,alg:main-rule}, we replace the unit price of each candidate $c$ with $\cost(c)$.
 
Similarly, the definition of Inclusion Proportionality for Solid Coalitions (IPSC)  from \Cref{sec:prop-axioms} extends naturally to the setting of PB. Intuitively, as before, a coalition is considered sufficiently represented if retaining some selected candidates for the remaining voters would prevent us from adding any unelected candidate supported by the coalition. The total cost that may be retained for the remaining voters depends on the relative sizes of the two groups, on the cost of the coalition's current representatives, and on the cost of one additional candidate. With unequal costs, the choice of this additional candidate matters. We distinguish \myemph{IPSC up to one}, where the condition must hold using the cost of some unelected candidate from the solid set, and \myemph{IPSC up to any}, where it must hold using the cost of every such candidate. The distinction parallels that between envy-freeness up to one good and up to any positively valued good in the allocation of indivisible goods~\citep{caragiannis2019unreasonable}.

\begin{definition}[IPSC up to one and IPSC up to any]\label{def:ipsc-one-any}
An outcome $W \in \feasibles$ satisfies \myemph{IPSC up to one} (respectively, \myemph{IPSC up to any}) if for every solid coalition $(S,X)$, either $X \subseteq W$ or, for \emph{some} (respectively, \emph{every}) $c \in X \setminus W$, there exists $T \subseteq W$ with
\[
    \cost(T) \leq
    \left(\cost(W \cap \periph_S(X)) + \cost(c)\right)
    \cdot \frac{n-|S|}{|S|}
\]
such that $X \cap \available(T \cup (W \cap \periph_S(X))) = \emptyset$.
\hfill $\lrcorner$
\end{definition}
 
Substituting unit costs, both variants become equivalent to \Cref{def:weak-ipsc}. Indeed, the choice of $c$ affects only the bound on $\cost(T)$.  The stronger axiom of IPSC up to any is not always satisfiable, even for \emph{budgeting instances}, that is, elections with a single budget limit $B$ and $\feasibles = \{P \subseteq C \colon \cost(P) \leq B \}$ (\Cref{thm:ipsc-up-to-any-not-satisfiable}). IPSC up to one, on the other hand, is satisfied by \therule{}.

\begin{restatable}[$\scriptstyle \spadesuit$]{theorem}{thmPbIpscOne}\label{thm:pb-ipsc-one}
\therule{} satisfies IPSC up to one.
\end{restatable}
\toappendix{
  \sv{\thmPbIpscOne*}
 
The proof is an adaptation of the argument from \Cref{sec:prop} to participatory budgeting. First, we adapt the technical notion of sequential proportionality (\Cref{def:seq-proportionality}) to the PB setting. In~\Cref{eq:sequential-proporitonality}, in the definition of sequential proportionality, we replace the number of selected
representatives and the total number of selected projects
by their respective costs. We also replace the additional
unit in both denominators by the cost of the most expensive
unselected project in $X$.
 
\begin{definition}[Sequential proportionality up to one]
Consider a sequence $\emptyset = W_0 \subset \cdots \subset W_r$ in $\feasibles^*$ with $|W_t| = t$ for all $t$, $W_r \in \feasibles$, and $\available(W_r) \cap \bigl(\bigcup_{i \in N} A_i\bigr) = \emptyset$.
For a solid coalition $(S,X)$ and $t \in \{0,\ldots,r\}$, write $M_t = \max_{c \in X \setminus W_t} \cost(c)$, with $M_t = 0$ if $X \subseteq W_t$.
We call the sequence \myemph{sequentially proportional up to one} if for each $t \in \{1, \ldots, r\}$ and every solid coalition $(S,X)$ such that $X \cap \available(W_{t-1}) \neq \emptyset$ we have
\begin{equation}\label{eq:pb-local-bound}
    \frac{|S|}{\cost(W_t \cap \periph_S(X)) + M_t} \leq \frac{n}{\cost(W_t) + M_t}.
\end{equation}
\end{definition}
 
As in \Cref{sec:prop}, the proof proceeds in two steps.
We first show that sequential proportionality up to one
implies IPSC up to one. We then establish that the sequence
of partial outcomes produced by \therule{} is sequentially
proportional up to one. 
\begin{restatable}{theorem}{thmPbIpscSufficient}\label{thm:pb-ipsc-sufficient}
Any sequence that is sequentially proportional up to one ends in an outcome satisfying IPSC up to one.
\end{restatable}
 
Unlike in the unit-cost setting, the cost of the most
expensive unselected project in $X$ may decrease as
projects are selected. However, the following observation
shows that any such decrease is compensated for by an
increase in the cost of the coalition's representatives:
For every solid coalition $(S,X)$ and all $0 \leq u \leq v \leq r$,
\begin{equation}\label{eq:pb-monotonicity}
    \cost(W_u \cap \periph_S(X)) + M_u \leq \cost(W_v \cap \periph_S(X)) + M_v.
\end{equation}
Indeed, adding a project outside $X$ leaves the maximum unchanged and cannot decrease the cost of the selected projects in $\periph_S(X)$. Adding a project $x \in X$ increases this cost by $\cost(x)$, since $X \subseteq \periph_S(X)$, and decreases the maximum by at most $\cost(x)$.
 
\begin{proof}[Proof of \Cref{thm:pb-ipsc-sufficient}]
Suppose that $W_r$ fails IPSC up to one. Then there is a solid coalition $(S,X)$ with $X \setminus W_r \neq \emptyset$ for which no $c \in X \setminus W_r$ admits a witness $T$ as in \Cref{def:ipsc-one-any}. In particular, taking $c$ with $\cost(c)=M_r$, we obtain that for every $T \subseteq W_r$ with
\[
    \cost(T) \leq \bigl(\cost(W_r \cap \periph_S(X)) + M_r\bigr) \frac{n-|S|}{|S|}
\]
we have
\begin{equation}\label{eq:pb-ipsc-failure}
    X \cap \available(T \cup (W_r \cap \periph_S(X))) \neq \emptyset.
\end{equation}
 
Taking $T=\emptyset$ in~\eqref{eq:pb-ipsc-failure} and using downward closure of $\feasibles^*$ gives $X \cap \available(W_0) \neq \emptyset$. Since every voter in $S$ approves every project in $X$, the terminal condition gives $X \cap \available(W_r) = \emptyset$. Let $t$ be the first step at which $X \cap \available(W_t) = \emptyset$. Then $X \cap \available(W_{t-1}) \neq \emptyset$.
 
We now construct a counterclaim that prevents the coalition
from obtaining an additional candidate from $X$.
Set $T = W_t \setminus \periph_S(X)$. Since $W_t \subseteq T \cup (W_r \cap \periph_S(X))$, downward closure of $\feasibles^*$ implies $X \cap \available(T \cup (W_r \cap \periph_S(X))) = \emptyset$. Thus, by~\eqref{eq:pb-ipsc-failure} and~\eqref{eq:pb-monotonicity},
\begin{align*}
    \cost(W_t \setminus \periph_S(X))
    &> \bigl(\cost(W_r \cap \periph_S(X)) + M_r\bigr) \frac{n-|S|}{|S|} \\
    &\geq \bigl(\cost(W_t \cap \periph_S(X)) + M_t\bigr) \frac{n-|S|}{|S|}.
\end{align*}
Using $\cost(W_t \setminus \periph_S(X)) = \cost(W_t) - \cost(W_t \cap \periph_S(X))$ and rearranging gives $\frac{|S|}{\cost(W_t \cap \periph_S(X)) + M_t} > \frac{n}{\cost(W_t) + M_t}$, contradicting~\eqref{eq:pb-local-bound}.
\end{proof}
 
To prove that \therule{} is sequentially proportional up to one, we extend the argument from \Cref{thm:protection}.
 
\begin{restatable}[Payment protection]{lemma}{lemPbPaymentProtection}\label{lem:pb-payment-protection}
Fix a purchase $t$, a budget level $h > 0$, and a solid coalition $(S,X)$. Let $c_t$ be the project selected at purchase $t$. If
\[
    X \cap \available(W_{t-1}) \neq \emptyset
    \quad\text{ and }\quad
    \frac{|S|}{\cost(W_{t-1} \cap \periph_S(X)) + M_{t-1}} > \frac{n}{h},
\]
then \therule{} charges $\cost(c_t)$ at level $h$, and voters in $S$ contribute at this level only if $c_t \in \periph_S(X)$.
\end{restatable}
\begin{proof}
We prove the lemma by induction on the purchase index $t$. Fix a purchase $t$, a budget level $h$, and a solid coalition $(S,X)$ satisfying the assumptions of the lemma. Assume that the assertion holds at every earlier purchase $u<t$, for every budget level and every solid coalition satisfying the corresponding assumptions.
 
We first show that \therule{} charges $\cost(c_t)$ at level $h$. Fix an arbitrary level $h' \geq h$ and choose some $x \in X \cap \available(W_{t-1})$. By downward closure of $\feasibles^*$, $x$ was also available before every earlier purchase $u<t$. Moreover, by~\eqref{eq:pb-monotonicity},
\[
    \frac{|S|}{\cost(W_{u-1} \cap \periph_S(X)) + M_{u-1}}
    \geq \frac{|S|}{\cost(W_{t-1} \cap \periph_S(X)) + M_{t-1}}
    > \frac{n}{h}
    \geq \frac{n}{h'}.
\]
Thus the induction hypothesis applies at level $h'$ at every earlier purchase $u<t$. Voters in $S$ could have contributed at this level only to purchases of projects from $\periph_S(X)$, so they collectively spent at most $\cost(W_{t-1} \cap \periph_S(X))$. Since they started with a total budget of $|S|h'/n$, their remaining budget immediately before purchase $t$ satisfies
\[
    \sum_{i \in S} b_{i,h'}
    \geq |S| \cdot \frac{h'}{n} - \cost(W_{t-1} \cap \periph_S(X))
    > M_{t-1}.
\]
 
Now fix any $y \in X \cap \available(W_{t-1})$. Since $(S,X)$ is a solid coalition, $S \subseteq \eligible_y(X)$. Therefore,
\[
    \sum_{i \in \eligible_y(X)} b_{i,h'}
    \geq \sum_{i \in S} b_{i,h'}
    > M_{t-1} \geq \cost(y),
\]
so $y$ is $(X,h')$-affordable. Since this holds for every available project in $X$ and every $h' \geq h$, and $X$ contains an available project, $X$ qualifies at level $h$. Hence the first level of the refinement chain is at most $h$, so \therule{} charges $\cost(c_t)$ at level $h$.
 
It remains to prove that voters in $S$ pay for $c_t$ at level $h$ only if $c_t \in \periph_S(X)$. Suppose that some voter $i \in S$ pays for $c_t$ at this level and that $c_t \notin \periph_S(X)$. By definition of the periphery, $i$ strictly prefers every project in $X$ to $c_t$. On the other hand, $i \in \eligible_{c_t}(P[h])$ means that $\{c_t\} \succeq_i C \setminus P[h]$. Thus $X \subseteq P[h]$. Moreover, $c_t \in P[h]$ and $c_t \notin X$, so the inclusion is proper.
 
We have already shown that $X$ qualifies at level $h$. Hence $P[h]$ has a proper subset that qualifies at level $h$, and the refinement procedure would continue to another set with level at most $h$. This contradicts the definition of $P[h]$ as the last set in the refinement chain whose level is at most $h$.
\end{proof}
 
\begin{restatable}{theorem}{thmPbSequentiallyProportional}\label{lem:pb-local-bound}
Every sequence of partial outcomes produced by \therule{}
is sequentially proportional up to one.
\end{restatable}
\begin{proof}
Let $W_0,\ldots,W_r$ be the sequence of partial outcomes produced by \therule{}, including completion. Both parts of \Cref{thm:refinement-possible} hold for positive project costs with $n\cost(C)$ in place of $n(|W|+1)$. Indeed, after purchasing the projects in $W$, each voter has spent at most $\cost(W)$ at each level $h \geq n\cost(C)$ and thus retains at least $\cost(C \setminus W)$, enough to finance any remaining project individually.
 
When purchases end, no voter approves any available project. By downward closure of $\feasibles^*$, no project can become available during completion. Thus the final outcome $W_r \in \feasibles$ satisfies the terminal condition. Since every voter in a solid coalition $(S,X)$ approves every project in $X$, it suffices to verify~\eqref{eq:pb-local-bound} for purchases.
 
Suppose that at some purchase $t$ a solid coalition $(S,X)$ satisfies
\[
    X \cap \available(W_{t-1}) \neq \emptyset
    \quad\text{ and }\quad
    \frac{|S|}{\cost(W_t \cap \periph_S(X)) + M_t} > \frac{n}{\cost(W_t) + M_t}.
\]
For every $u \in \{1,\ldots,t\}$, we have $\available(W_{t-1}) \subseteq \available(W_{u-1})$ and, by~\eqref{eq:pb-monotonicity},
\[
    \cost(W_{u-1} \cap \periph_S(X)) + M_{u-1}
    \leq \cost(W_t \cap \periph_S(X)) + M_t.
\]
Thus \Cref{lem:pb-payment-protection} applies at level $h = \cost(W_t) + M_t$ at each of the first $t$ purchases. At this level, \therule{} collected the full cost of each purchase, and voters in $N \setminus S$ alone paid for the projects in $W_t \setminus \periph_S(X)$. Their initial budget therefore satisfies
\[
    (n-|S|) \frac{\cost(W_t) + M_t}{n} \geq \cost(W_t) - \cost(W_t \cap \periph_S(X)).
\]
Rearranging gives $\frac{|S|}{\cost(W_t \cap \periph_S(X)) + M_t} \leq \frac{n}{\cost(W_t) + M_t}$, a contradiction.
\end{proof}
 
\begin{proof}[Proof of \Cref{thm:pb-ipsc-one}]
The result follows from \Cref{thm:pb-ipsc-sufficient,lem:pb-local-bound}.
\end{proof}
}
\begin{restatable}[$\scriptstyle \spadesuit$]{proposition}{thmIpscUpToAnyNotSatisfiable}\label{thm:ipsc-up-to-any-not-satisfiable}
There exists a budgeting instance with strict rankings in which no outcome satisfies IPSC up to any.
\end{restatable}
\toappendix{
  \sv{\thmIpscUpToAnyNotSatisfiable*}
\begin{proof}
Consider a budgeting instance with three voters, three projects, and $B=9$.
\begin{center}
    \begin{tabular}[t]{cc}
        \toprule
        Voters & Preferences\\
        \midrule
        $1,2$ & $a\succ b\succ c$\\
        $3$ & $c\succ b\succ a$\\
        \bottomrule
    \end{tabular}
    \hspace{3em}
    \begin{tabular}[t]{cc}
        \toprule
        Project & Cost\\
        \midrule
        $a$ & $9$\\
        $b$ & $6$\\
        $c$ & $4$\\
        \bottomrule
    \end{tabular}
\end{center}
The cheapest pair costs $10$, so at most one project fits the budget. A tick means the axiom holds. Otherwise, we give a blocking solid coalition $(S,X)$.
\begin{center}
    \begin{tabular}{cccc}
        \toprule
        Outcome $W$ & Budgeting IPSC & IPSC up to any & IPSC up to one\\
        \midrule
        $\emptyset$ & $(\{1,2\},\{a,b\})$ & $(\{1,2\},\{a,b\})$ & $(\{1,2\},\{a,b\})$\\
        $\{a\}$ & \tablecheck & $(\{3\},\{c\})$ & $(\{3\},\{c\})$\\
        $\{b\}$ & \tablecheck & $(\{1,2\},\{a\})$ & $(\{1,2\},\{a\})$\\
        $\{c\}$ & $(\{1,2\},\{a,b\})$ & $(\{1,2\},\{a,b\})$ & \tablecheck\\
        \bottomrule
    \end{tabular}
\end{center}
Hence, no outcome satisfies IPSC up to any. Moreover, no outcome satisfies both Budgeting IPSC and IPSC up to one, which proves \Cref{prop:ipsc-up-to-one-and-budgeting-ipsc}.
\end{proof}
}
 
Let us conclude this section with a short discussion on how our definitions of  IPSC up to one and  IPSC up to any relate to the existing notions in the literature. The simplest, and perhaps the most widely studied model that falls into our general framework is when there is a single budget limit $B$ and the feasible outcomes are defined as $\feasibles = \{P \subseteq C \colon \cost(P) \leq B \}$. In this specific model the axiom of Budgeting IPSC~\citep{aziz2021pb-ordinal} is a strong property that can always be satisfied. Below we recall its definition.
 
\begin{definition}[Budgeting IPSC \citep{aziz2021pb-ordinal}]\label{def:ipsc-pb-aziz}
An outcome $W \in \feasibles$ satisfies \myemph{Budgeting IPSC} if for every solid coalition $(S,X)$, either $X \subseteq W$ or
\[ \cost((W \cap \periph_S(X)) \cup \{c\}) > B\,\frac{|S|}{n}, \forall c \in X \setminus W.\]
\end{definition}
 
This axiom is similar in spirit, and very closely related to ours. This intuition is confirmed by \Cref{thm:ipsc-up-to-any-implies-budgeting-ipsc}, below.
 
\begin{restatable}[$\scriptstyle \spadesuit$]{proposition}{thmIpscUpToAnyImpliesBudgetingIpsc}\label{thm:ipsc-up-to-any-implies-budgeting-ipsc}
If $\feasibles = \{P \subseteq C \colon \cost(P) \leq B\}$ for some $B$, then IPSC up to any implies Budgeting IPSC with budget $B$.
\end{restatable}
\toappendix{
  \sv{\thmIpscUpToAnyImpliesBudgetingIpsc*}
\begin{proof}
Let $W$ satisfy IPSC up to any. Fix a solid coalition $(S,X)$ and an arbitrary $c \in X \setminus W$. Let $T$ be a witness for $c$ provided by \Cref{def:ipsc-one-any}. Since $c \notin \available(T \cup (W \cap \periph_S(X)))$ and $\feasibles^*=\feasibles$, we have
\begin{align*}
    B &< \cost(T \cup (W \cap \periph_S(X)) \cup \{c\}) \\
      &\leq \cost(T) + \cost(W \cap \periph_S(X)) + \cost(c) \\
      &\leq (\cost(W \cap \periph_S(X)) + \cost(c)) \cdot \frac{n}{|S|}.
\end{align*}
Rearranging gives the desired inequality.
\end{proof}
}
However, the implication does not hold for the up to one axiom. In fact, it can be incompatible with Budgeting IPSC. The following proposition is proved by the same example as \Cref{thm:ipsc-up-to-any-not-satisfiable}.
 
\begin{proposition}\label{prop:ipsc-up-to-one-and-budgeting-ipsc}
There exists a budgeting instance with strict rankings in which no outcome satisfies both Budgeting IPSC and IPSC up to one.
\end{proposition}

\section{\therule{} Retrieves Seq-Phragm\'en in the Approval Setting}\label{sec:phragmen-reconstruction}
 
An established drawback of SCR is its low proportionality degree and relatively weak empirical performance on approval ballots~\citep{kwa-pap-sko:scr-and-general-constraints}. The authors highlight the importance of designing a rule that retains the fairness guarantees of SCR while performing better in the approval setting. \therule{} achieves this goal. In particular, we show that, on approval ballots, \therule{} coincides with seq-Phragm\'en, regardless of the feasibility constraints, directly inheriting its corresponding fairness guarantees for committee elections~\citep{lac-sko:multiwinner-book,skowron:prop-degree,aaai/BrillFJL17-phragmen} and also for matroid constraints~\citep{mas-pie-sko:group-fairness}. 
 
For approval committee elections, there are prominent polynomial-time rules with guarantees on proportionality degree comparable to or stronger than those of seq-Phragm\'en~\citep{lac-sko:multiwinner-book}. These include MES and Local Search PAV, yet they are not committee-monotone. PAV itself is neither committee-monotone nor, unless $\mathrm{P}=\mathrm{NP}$, computable in polynomial time. Its sequential variant, sequential PAV, is committee-monotone and computable in polynomial time, and for moderate committee sizes it guarantees a higher proportionality degree than Phragm\'en's sequential rule, but it fails PJR. In contrast, seq-Phragm\'en satisfies PJR but fails EJR; whether EJR can be combined with committee monotonicity remains a major open problem in the field~\citep{lac-sko:multiwinner-book}. Taken together, these considerations make seq-Phragm\'en a strong established benchmark when polynomial-time computation, committee monotonicity, and PJR are all required.
 
On an approval ballot, voter $i$ ranks all members of $A_i$ in a single acceptable tier. We denote the supporters of a candidate $c$ by $N(c)=\{i\in N:c\in A_i\}$. Under seq-Phragm\'en, each voter starts with zero credit and earns $\nicefrac{1}{n}$ units per unit of time. As soon as the supporters of an available candidate $c$ together hold $1$ (or, in the PB case, $\cost(c)$), they purchase $c$ and spend all their current credit. Under general feasibility constraints, only candidates whose addition preserves feasibility are considered at each purchase~\citep{mas-pie-sko:group-fairness} (for PB, this means that the procedure continues as long as some unselected project approved by at least one voter fits within the remaining public budget).
\begin{theorem}
\label{prop:phragmen}
For every approval profile and every feasibility family
$\mathcal F$, \therule{} admits exactly the same
purchase sequences as the continuous-time procedure above.
\end{theorem}
 
\begin{proof}
First, we show how approval ballots simplify the selection procedure
in \Cref{subsec:selection}. Suppose $P$ qualifies at level $h$, and let $c$ be an available
candidate in $P$. Since $c\notin W$,
$c$ is $(P,g)$-affordable for every $g\ge h$. On approval
ballots, $\eligible_c(P)=\eligible_c(\{c\})=N(c)$,
so $c$ is also $(\{c\},g)$-affordable for every $g\ge h$.
Since $\{c\}$ contains an available candidate, it qualifies at
level $h$.

It follows that a qualifying set exists at a given level if and
only if a qualifying singleton exists at that level. Let $h$
be the earliest such level. If the current set in the refinement
contains more than one candidate, the singleton of any available
candidate in that set is a proper subset that qualifies at $h$.
Therefore, the refinement step chooses a proper
subset at level $h$. This continues until the rule reaches a
singleton, whose candidate is then purchased. Conversely, if $\{c\}$ qualifies at $h$, the rule can choose
$\{c\}$ as its starting set. A singleton has no proper subset
containing an available candidate, so the rule buys $c$ without
further refinement. Thus the possible next purchases are exactly
the candidates whose singletons qualify at $h$.
 
We induct on the number of purchases and show that after $k$ purchases, the
two rules admit the same purchase sequences at the same times; in particular, for each such sequence, \therule{} has collected the same payments as
seq-Phragm\'en at every budget level at or above the time of
the last purchase. For $k=0$, the sequence is empty and neither
rule has collected any payments.
 
Assume the claim holds after $k$ purchases, and fix a common
sequence of $k$ purchases. Let $t$ be the time of the last
purchase, or $0$ if $k=0$. At every budget level $h\ge t$, a voter's
balance is $h/n$ minus what she has paid so far in seq-Phragm\'en; in particular, it increases with $h$.
 
If a purchase has already taken place, no currently available
singleton can qualify below $t$. Its candidate was already
available before the last purchase, by downward closure of
$\mathcal F^*$. Its singleton did not qualify below $t$ then,
and the payments for that purchase could only decrease balances.
For $h\ge t$, an available candidate's singleton qualifies at level
$h$ if and only if its approvers can cover its cost at level $h$.
Let $s$ be the earliest such level for an available candidate.
If seq-Phragm\'en bought its next candidate at a time
$h<s$, then just before that purchase each voter would have
earned $h/n$ and made only the payments from the previous
purchases. These are exactly the balances at level $h$, so the
same candidate could be bought there, contradicting the choice
of $s$. Hence seq-Phragm\'en reaches time $s$ without
another purchase. At that time, its credits agree with the
balances at level $s$, so both rules have the same choices
for the next purchase.\looseness-1
 
Suppose both rules buy $c$. Its approvers have exactly enough
credit to cover its cost at time $s$. This follows from
continuous earning and holds also for purchases at the same
time, since a purchase can only decrease credits and remove
candidates from consideration. Before buying $c$, a voter has made the same earlier payments
at level $h\ge s$ as in seq-Phragm\'en. Since the budget at level $h$
starts at $h/n$ and the voter has earned $s/n$ by time $s$,
her balance at level $h$ exceeds her credit at time $s$ by
$(h-s)/n$.
Let $p_i$ be the total amount voter $i$ has paid before this
purchase. In seq-Phragm\'en, if she approves $c$, she
pays her entire remaining credit, $s/n-p_i$. In \therule{}, her
balance at level $h$ is $h/n-p_i$. Substituting
$\lambda=(h-s)/n$ into \Cref{def:minimax-payments} gives the same payment,
$h/n-p_i-(h-s)/n=s/n-p_i$.
Since these credits sum exactly to the cost of $c$, this $\lambda$ satisfies the condition of \Cref{def:minimax-payments}; the same holds for the case of PB.
This proves the induction
step.
 
After any common sequence of purchases, the two rules can buy
the same candidates next. If no available candidate has an
approver, both stop purchasing. Thus the two rules admit exactly the
same purchase sequences.\end{proof}
 
\section{Conclusion}
 
In this paper we have introduced \therule{}, a proportional voting rule for truncated rankings with ties and general feasibility constraints. We have developed the rule within a common framework that accommodates many collective decision problems, including committee elections with diversity requirements, public decisions on multiple issues, and elections with both positive and negative votes. We have also provided an axiomatic foundation for proportionality in this general setting: our extension of Inclusion Proportionality for Solid Coalitions (IPSC) remains satisfiable under arbitrary feasibility constraints; it generalizes and strengthens existing notions of proportionality from the literature. \therule{} satisfies this axiom. It runs in polynomial time; specifically, it uses polynomially many arithmetic operations and calls to an oracle that tests whether a given set of candidates can be extended to a feasible outcome.
 
For the specific model of committee elections, we have shown that \therule{} combines IPSC, committee monotonicity, and polynomial-time computation, resolving an open question from the literature. Thus, the rule can be viewed as producing a ranking of candidates whose first $k$ entries form a committee satisfying IPSC, for every $k$.  When voters submit approval ballots, the rule coincides with sequential Phragm\'en and inherits its strong proportionality-degree guarantees.
 
For participatory budgeting, we have extended \therule{} to account for unequal project costs. This extension satisfies IPSC up to one project under arbitrary feasibility constraints. In particular, to the best of our knowledge, it is the first rule for ranked ballots with provable proportionality guarantees for participatory budgeting with separate funding pools for different project categories.
 
An important next step is to develop faster implementations and evaluate the rule on realistic preferences and constraints. For the specific models of committee elections and participatory budgeting, we would like to compare \therule{} with other state-of-the-art rules, such as those indicated in \Cref{tab:contributions}.

{\small{\paragraph{Acknowledgements} 
The authors were supported by the European Union (ERC, PRO-DEMOCRA\-TIC, 101076570). Views and opinions expressed are however those of the authors only and do not necessarily reflect those of the European Union or the European Research Council. Neither the European Union nor the granting authority can be held responsible for them. Stanisław Kaźmierowski was also supported by the Polish National Science Centre through grant 2025/57/N/ST6/03281. Georgios Papasotiropoulos thanks OpenAI for providing access to ChatGPT through the ChatGPT for Academic Researchers program.}}

\vspace{-0.3cm}
\begin{figure}[h]
\centering
\includegraphics[width=0.2\linewidth]{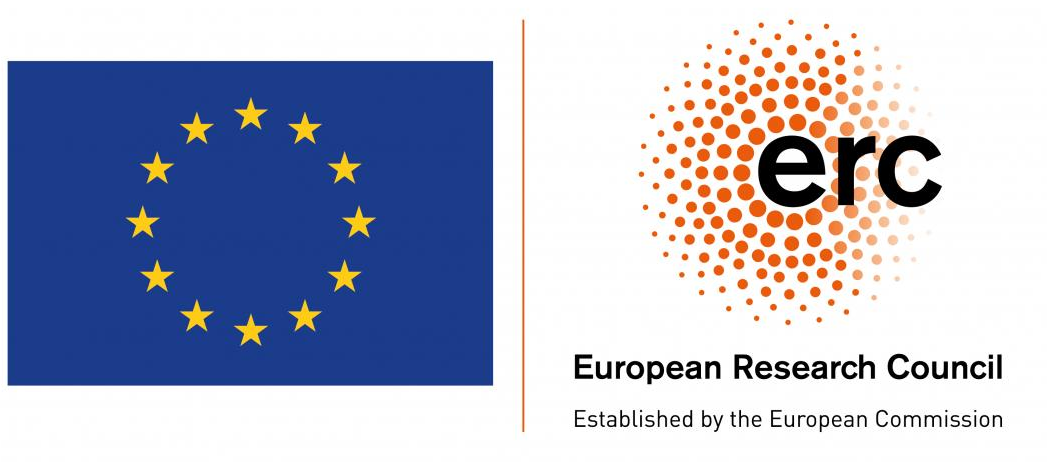}
\end{figure}


\bibliographystyle{plainnat}
\bibliography{biblio}

\clearpage
\appendix
\crefalias{section}{appendix}
\crefname{appendix}{appendix}{appendices}
\Crefname{appendix}{Appendix}{Appendices}

\section{Proofs Omitted from the Main Text}\label{app:proofs}
\appendixText

\end{document}